\RequirePackage{fix-cm}
\documentclass[aps,prl,10pt,twocolumn,superscriptaddress,nofootinbib,floatfix]{revtex4-2}
\usepackage[utf8]{inputenc}
\usepackage[T1]{fontenc}
\usepackage{amsmath,amssymb}
\usepackage{graphicx}
\usepackage[dvipsnames]{xcolor}
\usepackage{booktabs,longtable,needspace}
\usepackage{docmute}
\usepackage{tikz,pgfplots}
\pgfplotsset{compat=1.18}
\usetikzlibrary{arrows.meta,positioning,decorations.markings,decorations.pathmorphing}
\definecolor{lineblue}{RGB}{30,72,160}\definecolor{wavered}{RGB}{196,32,32}
\definecolor{inputamber}{RGB}{214,140,30}\definecolor{shapegreen}{RGB}{40,140,70}
\usepackage[colorlinks=true,linkcolor=blue!60!black,citecolor=blue!60!black,urlcolor=blue!60!black]{hyperref}
\newcommand{\C}{\mathcal C}
\newcommand{\dd}{\mathrm d}
\newcommand{\ii}{\mathrm i}
\newcommand{\Pt}{\widetilde P}
\newcommand{\Jt}{\widetilde J}
\newcommand{\sechead}[1]{\textit{#1}}
\newcommand{\EM}[1]{\hyperlink{em:#1}{[EM-#1]}}
\newcommand{\emhead}[2]{\par\noindent\setcounter{equation}{0}%
  \renewcommand{\theequation}{#1\arabic{equation}}\renewcommand{\theHequation}{EM#1.\arabic{equation}}%
  \hypertarget{em:#1}{}\sechead{#1. #2}---\ignorespaces}
\newif\ifappendSM \appendSMtrue
\newcommand{\SMwhere}{\ifappendSM appended after the End Matter\else at [URL will be inserted by publisher]\fi}
\newcommand{\SM}[1][]{SupMat~\cite{Supplement}}

\newsavebox{\trianglebox}
\newsavebox{\fitbox}
\newsavebox{\logicbox}
\makeatletter\AtBeginDocument{\global\let\SMsavedarstrut\@arstrut}\makeatother
\begin{document}
\title{A Legendre Representation of the Massive Cosmological Triangle}
\author{Taushif Ahmed}
\email{taushif.ahmed@ur.de}
\affiliation{Institute for Theoretical Physics, University of Regensburg, 93040 Regensburg, Germany}
\author{Syed Mehedi Hasan}
\email{syed-mehedi.hasan@ur.de}
\affiliation{Institute for Theoretical Physics, University of Regensburg, 93040 Regensburg, Germany}
\begin{abstract}
Particles coupled in pairs to the inflaton reveal themselves in primordial correlations only through loops. The massive triangle has resisted analytic treatment at generic mass and momentum. From its first four mass-expansion coefficients, we reconstruct a 19-function differential system for the physical correlator rather than loop master integrals. Its solution reduces to Legendre functions of a single massive line. We conjecture that it describes the full triangle at any mass, supported by direct loop integrations and exact massless and squeezed limits.
\end{abstract}
\maketitle

\textit{Introduction}---
Particles present during inflation can imprint their masses on primordial correlations, making the early Universe a probe of physics at the Hubble scale. Extracting these imprints motivates the cosmological collider program~\cite{Chen:2009zp,Baumann:2011nk,Noumi:2012vr,Arkani-Hamed:2015bza}. Some fields, however, cannot couple linearly to the inflaton: a symmetry-odd scalar, a charged particle, or a fermion can contribute to its three-point function, the bispectrum, only through loops~\cite{Chen:2016nrs,Chen:2016uwp,Kumar:2017ecc,Wang:2021qez,Qin:2023bjk}. For paired couplings, three cubic vertices generate a finite one-loop triangle~\cite{Qin:2026yuo,Borinsky:2026roj}. The shape and mass dependence of this contribution are needed to extract the particle spectrum from primordial non-Gaussianity. Yet determining the full triangle analytically, without restricting its external momenta or internal mass, remains an open problem.

At conformal coupling, $m^2=2H^2$, with $H$ the Hubble parameter, the rescaled scalar modes obey the flat-space wave equation and the triangle reduces to dilogarithms~\cite{Pimentel:2026kqc,Henn:2026lfz}, although its wavefunction master integrals contain elliptic sectors whose periods cancel in the corresponding flat-space wavefunction coefficient~\cite{Benincasa:2024ptf,McCune:2026qfy}. At other masses the propagators involve Bessel functions, and the loop momentum couples three time integrations. This obstructs the rational energy integrations that make the conformal calculation tractable. Massive bubbles admit analytic solutions~\cite{Xianyu:2022jwk,Liu:2024xyi,Liu:2026jzn}, whereas closed triangle results are restricted to two corrections about conformal coupling~\cite{Ahmed:2026xek} and the light- or heavy-mass limits~\cite{An:2018tcq,Ahmed:2026xek}. The triangle has been evaluated numerically~\cite{Borinsky:2026roj,Ahmed:2026xek} and represented by Mellin--Barnes integrals~\cite{McCune:2026vqb,McCune:2026mem}; its nonanalytic squeezed cosmological-collider signal and nearby terms are also known~\cite{Qin:2026yuo,McCune:2026mem}. None of these methods has yielded a comparably compact analytic representation of the complete triangle at both arbitrary mass and general momenta.


\begin{figure}[!tbp]
\centering
\sbox{\trianglebox}{
\begin{tikzpicture}[
  x=1mm, y=-1mm, inner sep=0pt, outer sep=0pt,
  font=\fontsize{10.3}{11}\selectfont,
  note/.style={font=\sffamily\fontsize{8.5}{10}\selectfont},
  small/.style={font=\fontsize{9}{10}\selectfont},
  leg/.style={draw=lineblue,line width=.95pt},
  massive/.style={draw=wavered,line width=.95pt,decorate,
    decoration={snake,amplitude=.55mm,segment length=2.2mm}},
  mom/.style={draw=lineblue,line width=.8pt,-{Stealth[length=1.5mm,width=1.2mm]}}]

  \fill[black!8] (.1,1.6) rectangle (61,5.2);
  \draw[black!35,line width=.45pt] (.1,5.2) -- (61,5.2);
  \node[note,text=black!65] at (45,3.4) {late-time boundary};

  \coordinate (t1) at (10,32);
  \coordinate (t2) at (31,16);
  \coordinate (t3) at (52,32);
  \foreach \i/\x in {1/3,2/31,3/59}{
    \draw[leg] (t\i) -- (\x,5.2);
    \fill[lineblue] (\x,5.2) circle[radius=.6mm];
  }
  \node[anchor=west] at (5.3,9.2) {$k_1$};
  \node[anchor=east] at (29.6,9.2) {$k_2$};
  \node[anchor=east] at (56.7,9.2) {$k_3$};
  \node[anchor=east,text=lineblue] at (5.6,21) {$\delta\phi$};

  \draw[massive] (t1) -- (t2);
  \draw[massive] (t2) -- (t3);
  \draw[massive] (t1) -- (t3);
  \path (t1) -- node[midway,sloped,above=1.5mm,small,text=wavered] {$-\cos\gamma_3$} (t2);
  \path (t2) -- node[midway,sloped,above=1.5mm,small,text=wavered] {$-\cos\gamma_1$} (t3);
  \path (t1) -- node[midway,below=1.6mm,small,text=wavered] {$-\cos\gamma_2$} (t3);
  \node[note,text=wavered] at (31,26.3) {$\sigma$ loop};
  \foreach \i in {1,2,3}{\fill (t\i) circle[radius=.85mm];}
  \node[anchor=north,small] at (11.2,34.0) {$(k_2+k_3)/k_1$};
  \node[anchor=west,small] at (33.0,14.6) {$(k_1+k_3)/k_2$};
  \node[anchor=north,small] at (50.8,34.0) {$(k_1+k_2)/k_3$};

  \node[note,anchor=east,text=black!65] at (86,3.4) {momenta};
  \coordinate (A) at (66.0,30);
  \coordinate (B) at (84.3,30);
  \coordinate (C) at (78.5,11.5);
  \draw[mom] (A) -- node[midway,below=1.1mm,text=black] {$k_2$} (B);
  \draw[mom] (B) -- node[midway,right=.9mm,text=black] {$k_1$} (C);
  \draw[mom] (C) -- node[midway,left=1.1mm,text=black] {$k_3$} (A);
  \node[small,text=wavered] at (70.4,27.6) {$\gamma_1$};
  \node[small,text=wavered] at (80.9,27.4) {$\gamma_3$};
  \node[small,text=wavered] at (77.9,16.9) {$\gamma_2$};
\end{tikzpicture}%
}
\typeout{TRIANGLEFIG width=\the\wd\trianglebox, height=\the\ht\trianglebox, depth=\the\dp\trianglebox}
\usebox{\trianglebox}
\caption{The triangle loop. At fixed mass each vertex and each line carries a Legendre function whose argument is set by the momentum triangle on the right: a ratio of sides at vertex $i$, and $-\cos\gamma_i$ on the line opposite to it, where $\gamma_i$ is the angle opposite $k_i$.}
\label{fig:triangle}
\end{figure}
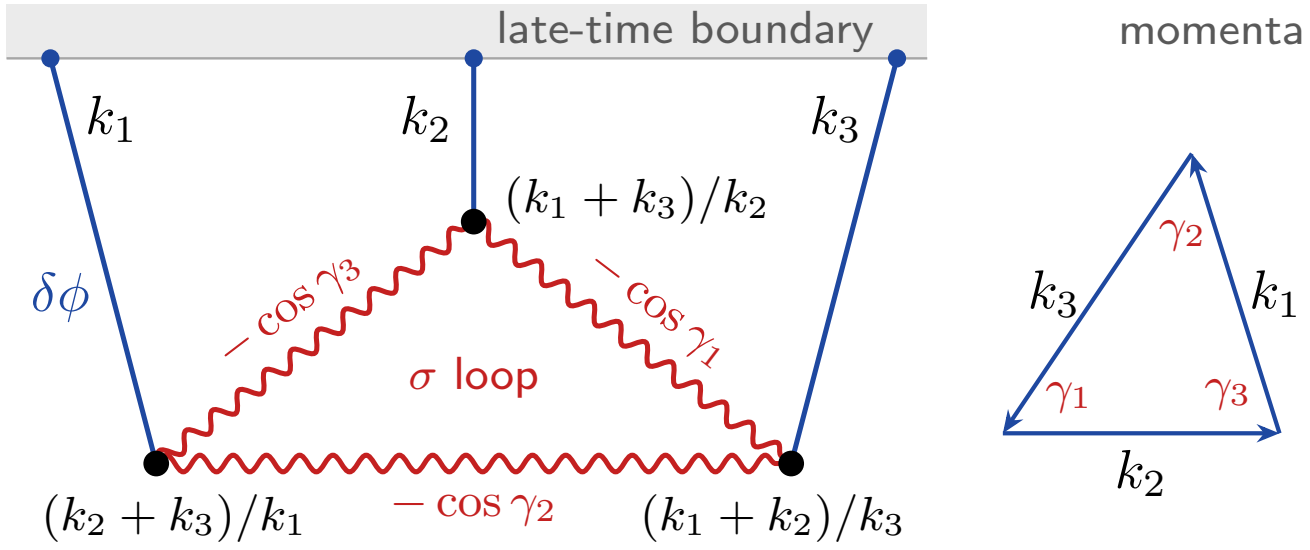

In this Letter we uncover a simple differential structure that provides a candidate analytic representation of the massive triangle. First, a massive-line energy-shift representation reveals a mass-dependent law for the pole below the leading total-energy singularity. Assuming that other loop regions do not alter this law, we reconstruct the previously unknown third correction about conformal coupling. Second, the three previously known coefficients and our new one reveal a closed differential system of only nineteen functions. Unlike existing differential-equation approaches based on wavefunction coefficients or master-integral reductions~\cite{Arkani-Hamed:2023kig,Chen:2026dqp,Chattopadhyay:2026jlq}, we reconstruct the system directly from the physical in--in correlator after summing the time-contour contributions. This avoids carrying intermediate functions that cancel in the observable. Its canonical form organizes successive mass corrections in the same six-letter alphabet~\cite{Henn:2013pwa}. Third, the homogeneous blocks of this system are symmetric squares of the differential equation for a single massive line, a striking simplification. The solution uses Legendre functions at six arguments fixed by the momentum triangle, requiring only one additional integral per vertex pair (Fig.~\ref{fig:triangle}). It solves the reconstructed system exactly at any mass; we test its conjectured equality with the full loop through direct integrations, massless poles, and the squeezed signal. The same strategy yields a seven-function system for the massive bubble~\EM{G}.

\textit{Setup}---
We consider a scalar $\sigma$ of mass $m$ coupled to the
inflaton $\phi$ through the kinetic portal
$(c/\Lambda^2)(\partial\phi)^2\sigma^2$
~\cite{Qin:2026yuo,Borinsky:2026roj,McCune:2026vqb}.
Expanding around the background $\phi_0(t)$ gives a
cubic interaction proportional to
$\dot\phi_0\,\delta\dot\phi\,\sigma^2$.
Three such vertices form the triangle of
Fig.~\ref{fig:triangle}.
With $\widetilde\phi=\delta\phi/H$ and
$s_\phi=-\dot\phi_0/|\dot\phi_0|$, we use the
normalization of Ref.~\cite{Ahmed:2026xek},
\begin{equation}\label{eq:norm}
 \langle\widetilde\phi_{\boldsymbol k_1}
 \widetilde\phi_{\boldsymbol k_2}
 \widetilde\phi_{\boldsymbol k_3}\rangle'_{\rm tri}
 =-\frac{s_\phi}{\pi^2 k_1k_2k_3}
 \left(\frac{c|\dot\phi_0|}{\Lambda^2}\right)^3\C ,
\end{equation}
where the prime removes the momentum-conserving
delta function. The function $\C$ is homogeneous
of degree $-3$ in the momenta; hence, up to an
overall momentum scale, it depends on two
momentum ratios and the mass. We write
\begin{equation}\label{eq:mass}
 \C(k;\nu)=\sum_{n\geq0}\delta^n C_n(k),\quad
 \delta=\tfrac12-\nu,\quad
 \nu^2=\tfrac94-m^2/H^2 .
\end{equation}
The index $\nu$ is real for $m\leq3H/2$ and
imaginary for $m>3H/2$. Conformal coupling
corresponds to $\delta=0$, while the massless
point is $\nu=3/2$. The coefficients
$C_0$~\cite{Pimentel:2026kqc,Henn:2026lfz}
and $C_1,C_2$~\cite{Ahmed:2026xek}
are known.

Throughout, $e_1=\sum_i k_i$ is the total energy,
$h_i=e_1-2k_i$, $x_i=2k_i/e_1$, and
$y_i=h_i/e_1=1-x_i$. Physical momentum triangles
satisfy $k_i>0$ and $h_i\geq0$. The folded
configuration $h_i=0$ corresponds to
$k_i=k_j+k_k$; the complete correlator remains
regular in this limit. Indices $(i,j,k)$ denote
permutations of $(1,2,3)$.

\textit{A pole law at zero total energy}---
The total energy $e_1=0$ lies outside physical kinematics
but can be reached by analytic continuation. The leading
singularity of the correlator is related to flat-space
scattering~\cite{Maldacena:2011nz,Raju:2012zr,
Benincasa:2018ssx,Bhowmick:2025mxh,Ansari:2025nng},
a key ingredient of the cosmological bootstrap
~\cite{Arkani-Hamed:2018kmz}. Unlike this leading term,
the subleading singularity probes information beyond
the flat-space limit~\cite{Arkani-Hamed:2025mce}.
We identify a simple mass-dependence law for the pole
\emph{one power below the leading singularity}.
Setting $k_3=1$ and $k_2=r>0$, we continue $k_1$
through the upper half-plane to $-(1+r)+u$, so
$e_1=u\to0$; see the Supplemental Material (SupMat)~\cite{Supplement}.

At conformal coupling the continued shape behaves as
$c_0(r)/u^2+b_0(r)/u$. The first mass correction has
no double pole, while its single-pole coefficient
$P_1(L;r)$ is quadratic in $L=\log u$.
To understand the higher-order coefficients $P_n$,
we represent a massive line as a superposition of
conformal lines with shifted energies
~\cite{Belrhali:2026ygh,Belrhali:2026jqe,
Grafe:2026dqn}. Its unshifted contribution has unit
weight at any mass. A shift at one line end changes
$u^{-2}$ to $(u+2\lambda Y)^{-2}$, where $Y$ is the
line energy. For fixed $Y>0$, the region
$\lambda\sim u/Y$ supplies an extra power of $u$
upon integration. Thus a single shifted end contributes
to the \emph{single}, rather than double, pole,
suggesting why the leading coefficient can remain
independent of the mass even when the next
coefficient changes.

Extending this argument to the loop requires care:
$Y$ is itself integrated over, and the contour is
pinched at $u=0$. We assume that the residual density
introduces no additional mass dependence at this pole
and that simultaneous shifts or soft-loop regions
generate no further singular contributions.
Under these assumptions the singular terms at fixed
$r$ are
\begin{equation}\label{eq:poles}
 \frac{c_0(r)}{u^2}
 +\frac{b_0(r)+\Phi(\delta,1+\partial_L)P_1(L;r)}{u},
\end{equation}
where
\begin{equation}\label{eq:phi}
 \Phi(\delta,z)=\frac{\sin\pi\delta}{\pi}
 \frac{\Gamma(z+\delta)\Gamma(z+1-\delta)}
 {\Gamma(z)\Gamma(z+1)}
\end{equation}
is the normalized Mellin multiplier of the energy-shift
weight~\EM{A}. Its argument $1+\partial_L$ means
that the derivatives act on $P_1$. Since $P_1$ is
quadratic, only the first two derivatives contribute.
In particular, $\Phi(\delta,1)=\delta(1-\delta)$
fixes the $L^2$ coefficient, and $\Phi$ is invariant
under $\delta\to1-\delta$ (equivalently,
$\nu\to-\nu$). This symmetry is expected because
the physical propagator depends on $\nu^2$, not
on the sign of $\nu$.

The two late-time scaling dimensions $3/2\pm\nu$
govern the mass dependence of this shifted-line
contribution, as made explicit in
Eq.~\eqref{eq:pole-evolution}. Expanding the multiplier
in $\delta$ then determines the higher single-pole
coefficients from $P_1$. With primes denoting
$\partial_L$,
\begin{align}
 P_2&=-P_1+P_1'-P_1'',\nonumber\\
 P_3&=-2\zeta_3 P_1'+3\zeta_4 P_1''.
 \label{eq:law23}
\end{align}
The known $C_2$, continued independently to
$e_1=0$, satisfies the first relation at thirteen
momentum ratios (Table~\ref{tab:checks}).
The second predicts that the previously unknown
$P_3$ is \emph{linear} in $L$, giving a constraint
on the third mass correction before evaluating
it at general momenta.

\textit{From the pole to the third coefficient}---
Can a singularity outside physical kinematics constrain
the triangle at physical momenta? The known $C_2$
provides a test. It is expressed as rational prefactors
times polylogarithms, with integer coefficients over
a common denominator~\cite{Ahmed:2026xek}.
Keeping this basis but treating the coefficients as
unknowns, folded regularity and the function along
one folded edge leave 49 undetermined combinations.
Using the LLL lattice-reduction algorithm
~\cite{Lenstra:1982eee}, five high-precision interior
values suffice to recover the integer coefficients.
Requiring the double pole at $e_1=0$ to vanish reduces
this to two values. Remarkably, imposing also the
single-pole relation of Eq.~\eqref{eq:law23},
which depends only on $C_1$, eliminates the need
for any interior input: the folded-edge data and
the two pole constraints recover the complete
published $C_2$. The result reproduces eighteen
withheld interior values (Table~\ref{tab:checks}),
while modified pole laws fail (SupMat~\cite{Supplement}).
Since the known $C_2$ helped identify the law,
this is a retrospective consistency test.

\emph{The central principle is that singularity data
at zero total energy, together with regularity and
known values on folded momentum configurations,
can determine the complete momentum dependence
of a cosmological correlator.}

We next apply this principle to reconstruct the
previously unknown $C_3$. Its folded-edge values
cannot be reproduced using the rational prefactors
of $C_2$, but admit those of $C_1$,
$1/(e_1h_jh_k)$, multiplying weight-five
polylogarithms symmetric under
$k_j\leftrightarrow k_k$. These prefactors also
exclude a double pole at $e_1=0$.
We impose folded regularity, the predicted
single pole $P_3$, the squeezed-limit logarithms,
a last-entry restriction motivated by $C_1$,
and a folded-edge function determined from
direct integrations. Nineteen combinations of
ansatz coefficients remain unconstrained; all
vanish on the folded edges and have no pole
at $e_1=0$. A small-integer reconstruction using
four interior loop values selects a single
candidate. The resulting $C_3$ agrees with a
withheld scalene triangle and two further shapes
evaluated after the prediction
(Table~\ref{tab:checks}). Changing either
zeta-value coefficient in $P_3$ still permits
a fit to the folded edge but produces an error
of at least $10^{-8}$ at the withheld point,
far beyond its numerical uncertainty (SupMat~\cite{Supplement}).

\begin{table}[!tbp]
\caption{Largest discrepancies in reconstruction
and validation. The $C_3$ and fixed-mass comparisons
use direct loop integrations, the latter at
$(1,1.2,0.9)$. The $C_4$--$C_{10}$ pole law and
mass-reflection checks test internal consistency
of the differential system. The massless row
compares Eq.~\eqref{eq:light} with
Eq.~\eqref{eq:shape} at $(1,1,1)$,
$(1,1.2,0.9)$, and $(1,0.8,0.6)$.}
\label{tab:checks}
\begin{ruledtabular}
\begin{tabular}{ll}
Comparison & Discrepancy\\
Continued $P_2$, 13 ratios
 & $1.06\times10^{-43}$ (abs.)\\
Recovered $C_2$, 18 held-out shapes
 & $<4.03\times10^{-29}$ (rel.)\\
$C_3$, held-out and two predictions
 & $3.3\times10^{-14}$ (abs.)\\
Single pole, $C_4$--$C_{10}$, $r=1/2$
 & $2\times10^{-59}$ (abs.)\\
Fixed mass vs. loop, $|\nu|\leq1.5$
 & $3\times10^{-7}$ (rel.)\\
Massless poles $a_4,a_3$, three shapes
 & $<6.2\times10^{-12}$ (rel.)\\
$\C(\nu)-\C(-\nu)$, three masses
 & $<5.1\times10^{-30}$ (abs.)
\end{tabular}
\end{ruledtabular}
\end{table}

\textit{The mass expansion as a differential equation}---
So far, each mass order has required new integrals.
Yet the four coefficients exhibit an unexpected
closure. After removing their rational prefactors,
the functions at order $n$ are polylogarithms of
uniform weight $n+2$ in the six letters $x_a,y_a$
(compared with weight $n+4$ for the tree-level
triple exchange~\cite{Ahmed:2026qtc}).
Even orders share the prefactors of $C_0$,
and odd orders those of $C_1$.
Differentiation lowers the polylogarithmic weight
by one and expresses the result in terms of
lower-weight functions multiplying $\dd\log L$
for each letter $L$. A priori, each new mass
order could require additional independent
functions. Surprisingly, the derivatives of
the functions appearing in $C_0,\ldots,C_3$
close within a common function space, governed
by the same rational coefficient matrices at
successive orders. This recurring structure
suggests that the mass expansion can be
organized into a fixed differential system.

Taking these derivatives and eliminating dependent
combinations reveals that only nine independent
functions in each of the even- and odd-order
sectors are needed. Together with the constant,
they form a 19-dimensional differential system.
This number is unrelated to the nineteen
undetermined coefficients in the $C_3$
reconstruction above. The functions can be
organized into one constant, three vertex triples,
and three triples associated with pairs of
vertices. Their derivatives with respect to the
momentum ratios, at fixed mass, obey
\begin{align}
 &\dd f=\left[
 \delta\sum_L A_L\,\dd\log L+
 s(\delta)\sum_{a=1}^3 E_a\,\dd\log x_a
 \right]f,
 \label{eq:system}\\
 &s(\delta)=\tfrac12\delta^3
 [\psi'(1+\delta)-\psi'(1-\delta)], \qquad f\in\mathbb C^{19}.
 \label{eq:source}
\end{align}
Here $\psi=\Gamma'/\Gamma$, and $A_L,E_a$
are constant rational matrices. The $A_L$
exchange even and odd components and satisfy
the integrability conditions, while each $E_a$
couples the constant to an even component.
Apart from the source term, which begins at
$s=-2\zeta_3\delta^4+\mathcal O(\delta^6)$,
Eq.~\eqref{eq:system} has the canonical
$\dd\log$ form familiar from Feynman
integrals~\cite{Henn:2013pwa}: the mass
deformation $\delta$ plays the role of the
dimensional regulator, and successive orders
involve iterated integrals over the same
six-letter alphabet.

\begin{figure}[!htb]
\centering
\sbox{\logicbox}{
\begin{tikzpicture}[
  x=1mm, y=-1mm, inner sep=0pt, outer sep=0pt,
  font=\fontsize{10.3}{11}\selectfont,
  note/.style={font=\sffamily\fontsize{8.5}{10}\selectfont},
  flow/.style={-{Stealth[length=1.35mm,width=1.1mm]},line width=.55pt},
  test/.style={flow,draw=black!60,dash pattern=on 1.25pt off 1.15pt},
  box/.style={rounded corners=1.4pt}]

  \fill[box,inputamber!16] (.4,5.4) rectangle (17.6,16.6);
  \node (coeff) at (9,9.6) {$C_0,\ldots,C_3$};
  \node[note] at (9,13.8) {coefficients};
  \fill[box,inputamber!16] (24.2,5.4) rectangle (39.8,16.6);
  \node[note,align=center] (system) at (32,11.0) {19-function\\system};
  \draw[flow] (17.9,11.0) -- (23.9,11.0);
  \draw[flow] (40.1,11.0) -- (45.7,11.0);

  \fill[box,black!6] (46,1.6) rectangle (86,16.6);
  \node (one) at (52.5,9.6) {$1$};
  \node (vertices) at (66.5,9.6) {$V^j,V^k$};
  \node[text=wavered] (pair) at (80.5,9.6) {$W^i$};
  \node[note] at (52.5,13.8) {constant};
  \node[note] at (66.5,13.8) {vertices};
  \node[note,text=wavered] at (80.5,13.8) {pair};
  \draw[flow,shorten <=1mm,shorten >=1mm] (one) -- (vertices);
  \draw[flow,shorten <=1mm,shorten >=1mm] (vertices) -- (pair);
  \draw[flow,black!65,rounded corners=.8mm]
    (52.5,7.6) -- (52.5,4.4) -- (80.5,4.4) -- (80.5,7.3);

  \fill[box,wavered!9] (46,20.2) rectangle (86,31.4);
  \node[note,text=wavered] (line) at (66,23.8) {Legendre function of one line};
  \node[text=wavered] at (66,28.2) {$P_{-\delta}(1+2\lambda)$};
  \draw[flow] (66,16.9) -- (66,19.9);
  \fill[box,shapegreen!14] (29.4,20.2) rectangle (43.6,31.4);
  \node[note] at (36.5,23.8) {shape};
  \node at (36.5,28.2) {$\C(k;\nu)$};
  \draw[flow] (45.7,27.6) -- (43.9,27.6);

  \node[note,anchor=east,text=black!70] (looptest) at (24.6,23.2) {loop integration};
  \node[note,anchor=east,text=black!70] (softtest) at (24.6,29.0) {known limits};
  \draw[test] ([xshift=.9mm]looptest.east) -- (29.1,25.0);
  \draw[test] ([xshift=.9mm]softtest.east) -- (29.1,27.8);
\end{tikzpicture}%
}
\typeout{LOGICFIG width=\the\wd\logicbox, height=\the\ht\logicbox, depth=\the\dp\logicbox}
\usebox{\logicbox}

\caption{Four mass-expansion coefficients reveal a
19-function system organized into constant, vertex,
and pair layers. Legendre functions solve the system
at fixed mass; dashed arrows indicate independent
tests of the resulting shape.}
\label{fig:logic}
\end{figure}
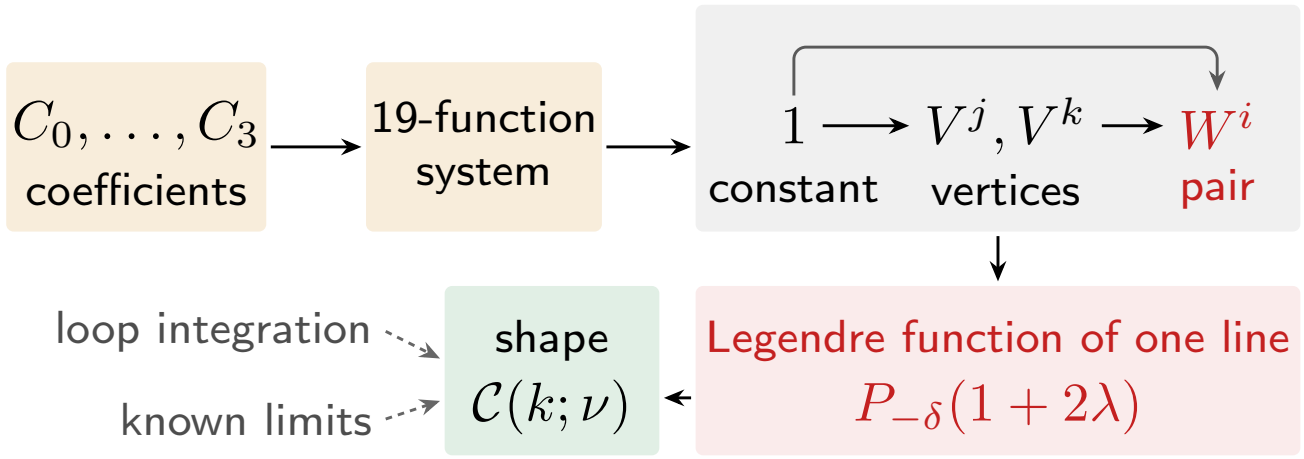

Differential equations have been developed using
kinematic flow, integration by parts, and twisted
cohomology for cosmological wavefunctions and
massive tree-level correlators
~\cite{Arkani-Hamed:2023kig,Arkani-Hamed:2023bsv,
De:2023xue,Chen:2023iix,Gasparotto:2024bku,
Baumann:2026atn}, including multivariate
hypergeometric solutions
~\cite{Chen:2024glu,Liu:2024str,Raman:2025tsg}.
Recently, IBP and $\dd\log$ equations have also
been extended to strongly mixed cosmological
bispectra~\cite{Chattopadhyay:2026jlq}.
For massive loops, related methods construct
systems for master integrals
~\cite{Chen:2026dqp,Chen:2026vll};
see also Refs.~\cite{Bassett:2026igj,
Bassett:2026fpk,Sachs:2026gcr}.
Our approach is different: we reconstruct the
differential structure from the mass-expansion
coefficients of the fully integrated physical
in--in triangle, rather than reducing a family
of loop master integrals. The resulting system
contains only functions that survive in the
physical correlator and requires no separate
elliptic sectors, despite their appearance in
intermediate loop representations
~\cite{Benincasa:2024ptf,McCune:2026qfy,
Ahmed:2026xek}.

Folded regularity, permutation symmetry, and
normalization of the constant fix the boundary
data of the reconstructed system. Setting $s=0$
reproduces $C_0$, $C_1$, and $C_2$, including
their constants. The leading source term,
$-2\zeta_3\delta^4$, reproduces the reconstructed
$C_3$ term by term. The next term,
$-4\zeta_5\delta^6$, was inferred from the
fifth Taylor coefficient obtained by numerical
loop integration; Eq.~\eqref{eq:source} extends
this pattern. We conjecture that the same system
and source hold at every mass order. They would
then determine all higher coefficients without
additional loop integrations. The predicted
fourth correction, of weight six, is given in SupMat~\cite{Supplement}.

\textit{Solution at fixed mass}---
The mass expansion is restricted to the vicinity
of conformal coupling, but the differential
system~\eqref{eq:system} can be solved at any
fixed mass. Remarkably, a change of basis
organizes its nineteen functions into a simple
hierarchy: one constant, three vertex blocks
$V^i$, and three pair blocks $W^i$, each
containing three functions. Here $V^i$
describes vertex $i$, while $W^i$ describes
the pair of vertices $(j,k)$ connected by
the internal line opposite vertex $i$, with
$\{i,j,k\}=\{1,2,3\}$. The equations are
triangular: the vertex blocks depend only
on the constant, while each pair block
$W^i$ also depends on the two vertex blocks
$V^j$ and $V^k$
[Fig.~\ref{fig:logic}].
The system can therefore be solved sequentially,
first for the vertices and then for the pairs.

The crucial simplification is that the homogeneous
equation of every triple is the symmetric square
of the differential equation for a single massive
line. If $v=(p,j)$ solves the two-component line
equation, then $\Sigma(v)=(p^2,pj,j^2)$ solves
the homogeneous triple equation. Its regular
line solution is $v=(P,J)$, where
\begin{align}
& P(\lambda)={}_2F_1(\delta,1-\delta;1;-\lambda)
             =P_{-\delta}(1+2\lambda),\nonumber\\
& J(\lambda)=\lambda P+
 \lambda(1+\lambda)P'/\delta .
 \label{eq:line}
\end{align}
Here $P_{-\delta}$ is a Legendre function whose
degree is fixed by the mass, and
$P'=\partial_\lambda P$ gives the energy-shift
weight introduced in Eq.~\eqref{eq:phi}.
The same line equation therefore governs all
six triples; only its argument changes.
At vertex $i$, $\lambda_i=y_i/x_i$, giving
$1+2\lambda_i=(k_j+k_k)/k_i$.
For the opposite pair,
$\Lambda_i=-y_i/(x_jx_k)$, so that
$1+2\Lambda_i=-\cos\gamma_i$, where
$\gamma_i$ is the angle opposite $k_i$
[Fig.~\ref{fig:triangle}].

The remaining sources are incorporated by
variation of constants. For a vertex, subtracting
$(D,\tfrac12,0)$, with $D=2s/\delta$, reduces
the equation to a single source. Its particular
solution involves products of two line solutions
and can also be evaluated without quadrature
~\EM{C}. Folded regularity at $\lambda=0$
leaves one coefficient $\alpha$. For a pair,
regularity on its folded edge fixes two
components in terms of the vertex solutions,
leaving one constant $w_0$. Transport to
generic momenta requires only one additional
integral over products of line solutions, with
the two vertex triples acting as sources~\EM{D}.
Permutation symmetry makes $\alpha$ and $w_0$
common to all vertex and pair blocks,
respectively. Their closed forms are
identified numerically from the regular solution:
\begin{align}
& \alpha=\tfrac12\delta^3
 [\psi''(\delta)+\psi''(1-\delta)],\nonumber\\
& w_0=-\tfrac12
 [1+(\pi\delta/\sin\pi\delta)^4+D^2].
 \label{eq:constants}
\end{align}
Inverting the change of basis expresses the
even numerators $M_{jk},N_i$ and the odd
numerator $F_i$ as linear combinations of
the vertex and pair components~\EM{D}.
Restoring their rational prefactors yields
\begin{equation}\label{eq:shape}
 \C=\frac1{\delta^2}\sum_i
 \left[
 \frac{2k_i M_{jk}}{(h_jh_k)^2}
 -\frac{2k_i N_i}{(e_1h_i)^2}
 +\frac{F_i}{e_1h_jh_k}
 \right],
\end{equation}
where the sum runs over cyclic $(i,j,k)$.
The apparent singularity at $\delta=0$
is removable, and the limit reproduces $C_0$.

Equation~\eqref{eq:shape} is our main result:
the massive triangle is represented using
Legendre functions at six momentum-dependent
arguments and only one additional integral
per vertex pair. This representation solves
Eq.~\eqref{eq:system} exactly at fixed mass;
its conjectured equality with the complete
loop at arbitrary mass is tested below.

\textit{Checks}---
An independent series solution of
Eq.~\eqref{eq:system} agrees with the Legendre
representation~\eqref{eq:shape} for real and imaginary $\nu$ (SupMat~\cite{Supplement}). The predicted
$C_4$--$C_{10}$ reproduce the zero-total-energy
pole law~\eqref{eq:phi}, and the solution satisfies
$\C(\nu)=\C(-\nu)$, a nontrivial symmetry not
manifest in the differential system
(Table~\ref{tab:checks}).

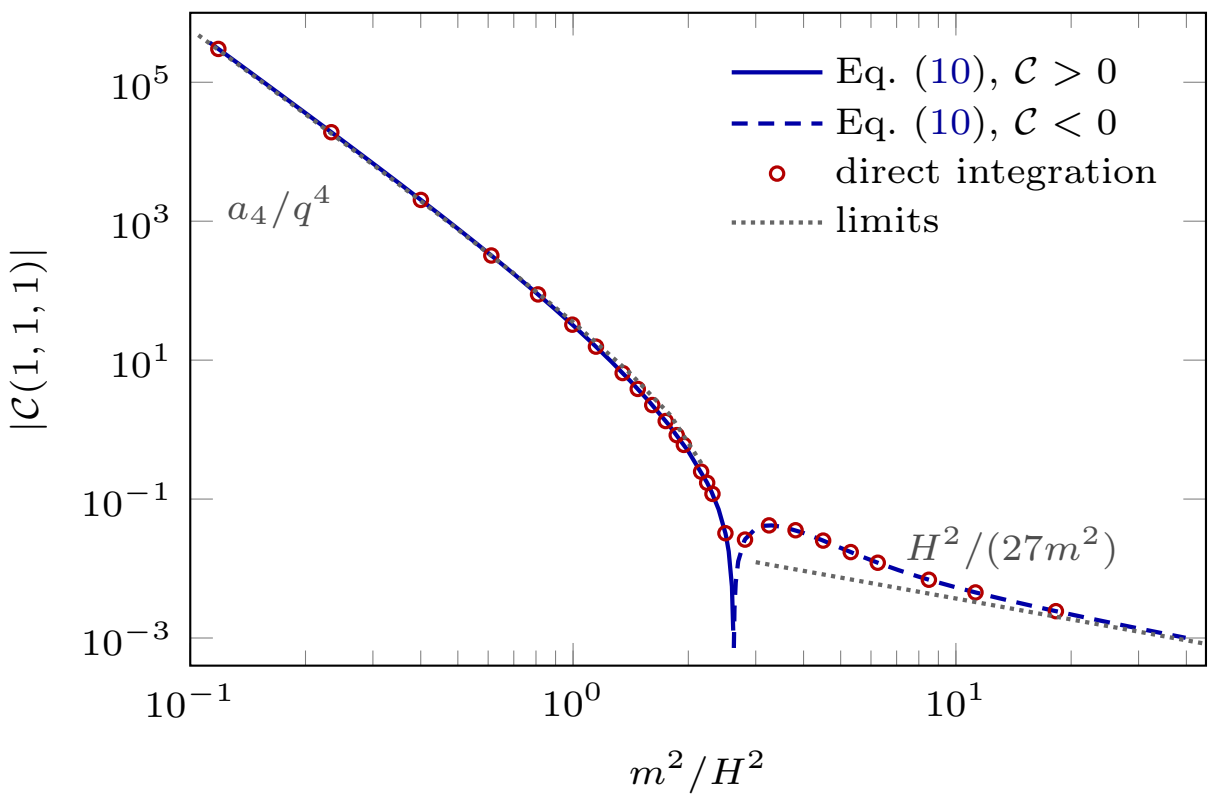
\begin{figure}[!tbp]
\centering
\sbox{\fitbox}{\begin{tikzpicture}[font=\scriptsize]
\begin{loglogaxis}[
 width=8.3cm,height=5.9cm,
 xmin=0.1,xmax=45,ymin=4e-4,ymax=1e6,
 xlabel={$m^2/H^2$},ylabel={$|\mathcal C(1,1,1)|$},
 xlabel style={font=\scriptsize},ylabel style={font=\scriptsize},
 tick label style={font=\scriptsize},
 ytick={1e-3,1e-1,1e1,1e3,1e5},
 legend style={font=\scriptsize,draw=none,fill=none,at={(0.98,0.97)},anchor=north east,row sep=-1pt},
 legend cell align=left,
 clip mode=individual]
 \addplot[blue!65!black,thick] coordinates {(0.112202,374989) (0.125893,235643) (0.141254,147959) (0.158489,92812.8) (0.177828,58149.6) (0.199526,36380.7) (0.223872,22721.9) (0.251189,14161.7) (0.281838,8804.67) (0.316228,5457.7) (0.354813,3371.04) (0.398107,2073.31) (0.446684,1268.69) (0.501187,771.665) (0.562341,465.988) (0.630957,279.001) (0.707946,165.356) (0.794328,96.8221) (0.891251,55.8771) (1,31.6898) (1.12202,17.5951) (1.25893,9.51608) (1.41254,4.97766) (1.58489,2.49091) (1.77828,1.17037) (1.99526,0.497127) (2.23872,0.17252) (2.3,0.12687) (2.4,0.0710347) (2.5,0.03226) (2.51189,0.0285315) (2.55,0.0176326) (2.6,0.00551513) (2.62,0.00127967)};
 \addlegendentry{Eq.~\eqref{eq:shape}, $\mathcal C>0$}
 \addplot[blue!65!black,thick,densely dashed] coordinates {(2.63,0.000718629) (2.64,0.00264089) (2.66,0.00626744) (2.7,0.0127152) (2.8,0.0249055) (2.81838,0.0266373) (3,0.0376728) (3.16228,0.0412906) (3.3,0.0417718) (3.54813,0.0395984) (3.98107,0.0328254) (4.46684,0.0256685) (5.01187,0.0197062) (5.62341,0.0151852) (6.30957,0.0118834) (7.07946,0.00948595) (7.94328,0.00772148) (8.91251,0.00639178) (10,0.00536292) (11.2202,0.00454717) (12.5893,0.00388708) (14.1254,0.0033442) (15.8489,0.00289199) (17.7828,0.00251149) (19.9526,0.00218868) (22.3872,0.00191298) (25.1189,0.00167618) (28.1838,0.00147182) (31.6228,0.00129475) (35.4813,0.00114079) (39.8107,0.00100651)};
 \addlegendentry{Eq.~\eqref{eq:shape}, $\mathcal C<0$}
 \addplot[only marks,mark=o,mark size=1.25pt,red!70!black,semithick] coordinates {(2.24,0.17146) (2.16,0.248129) (1.9475,0.602254) (1.8656,0.832342) (1.7459,1.32748) (1.61,2.25648) (1.4756,3.85089) (1.3475,6.52013) (1.1475,15.6423) (0.9956,32.3975) (0.81,88.2945) (0.6116,320.849) (0.4004,2023.38) (0.2336,19085.2) (0.1184,301878) (2.3125,0.118736) (2.5,0.03226) (2.8125,0.0260982) (3.25,0.0417951) (3.8125,0.0355741) (4.5,0.0252425) (5.3125,0.0172475) (6.25,0.0121169) (8.5,0.00689763) (11.25,0.004530) (18.25,0.002434)};
 \addlegendentry{direct integration}
 \addplot[black!60,densely dotted,thick] coordinates {(0.105,476604) (0.15,112067) (0.2,34631.2) (0.3,6516.66) (0.45,1192.58) (0.7,177.35) (1,35.234) (1.4,6.71758) (1.8,1.5866) (2.2,0.282568)};
 \addlegendentry{limits}
 \addplot[black!60,densely dotted,thick,forget plot] coordinates {(3,0.0123457) (5,0.00740741) (8,0.00462963) (12,0.00308642) (20,0.00185185) (30,0.00123457) (44,0.000841751)};
 \node[font=\scriptsize,anchor=west,text=black!70] at (axis cs:0.112,1.6e3) {$a_4/q^4$};
 \node[font=\scriptsize,anchor=south,text=black!70] at (axis cs:14,5.5e-3) {$H^2/(27m^2)$};
\end{loglogaxis}
\end{tikzpicture}%
}
\typeout{FIGSIZE mass width=\the\wd\fitbox\space height=\the\ht\fitbox\space depth=\the\dp\fitbox}
\usebox{\fitbox}
\caption{Equilateral triangle versus mass.
The Legendre representation (curve) agrees with
direct loop integrations (circles)
~\cite{Ahmed:2026xek}. Dotted lines indicate
the massless and heavy-mass limits. The
correlator changes sign near $m^2=2.63H^2$.}
\label{fig:mass}
\end{figure}

Direct loop integrations agree with
Eq.~\eqref{eq:shape} across light and heavy
masses (Fig.~\ref{fig:mass}), including at
generic unequal momenta and beyond the
convergence region of the conformal expansion
(Table~\ref{tab:checks}; SupMat~\cite{Supplement}).
Without using them as input, the solution
also reproduces both leading coefficients
of the fourth-order massless pole,
$q^4\C=a_4+q\,a_3+O(q^2)$,
where $q=3/2-\nu$~\cite{An:2018tcq,Ahmed:2026xek},
and approaches the heavy-mass prediction
$\C\to-H^2/(m^2e_1^3)$
~\cite{Ahmed:2026xek}~\EM{F}.

\textit{The squeezed signal}---
A further independent test is the cosmological-collider
signal. We take $k_3\to0$ at fixed mass, defining
$t=2k_3/e_1\to0$ and holding $(k_1-k_2)/k_3$
fixed. In this limit only the soft-vertex block
has nonzero exponents, $\pm2\delta$.
Continuing its regular Legendre solution to
large $\lambda_3$ determines the signal amplitude.
In the complete correlator, the second mode
starts two powers later, giving
\begin{align}
 &e_1^3\C_{\rm sig}
 =\mathcal A(\delta)t^{2\delta}
 [1+(\tfrac32+\delta)t+\cdots]\nonumber\\
 &\qquad\qquad+(\delta\to1-\delta),
 \label{eq:signal}\\
 &\mathcal A(\delta)
 =-\frac{\pi^3\delta^2(3+2\delta)\cos\pi\delta}
 {(1+\delta)(1+2\delta)\sin^3\pi\delta}
 \frac{\Gamma(1-2\delta)^2}
 {\Gamma(1-\delta)^4}.
 \label{eq:amp}
\end{align}
For heavy fields, $\nu=\ii\mu$ with $\mu>0$,
the two branches are complex conjugates and
oscillate in $\log t$ with frequency $2\mu$,
the characteristic signal of a massive
particle pair~\cite{Arkani-Hamed:2015bza,Qin:2023bjk}.
After restoring the vertex normalization,
Eq.~\eqref{eq:amp} agrees exactly with the
amplitude and phase obtained directly from
the loop~\cite{Qin:2026yuo}~\EM{E}.
Thus the Legendre representation reproduces
the characteristic oscillations of a massive
particle pair, including their amplitude and
phase, while providing a candidate description
of the complete triangle at general momenta.

\textit{Conclusions}---
We have uncovered a remarkably simple differential
structure underlying the massive cosmological triangle.
Starting from its first four mass-expansion coefficients,
we reconstructed a 19-function system directly for the
physical in--in correlator, without reducing a family
of loop master integrals. Its triangular structure
reduces the problem to the symmetric square of a
second-order Legendre differential equation.
The resulting representation, built from Legendre
functions and one integral per vertex pair, solves
the reconstructed system exactly at any fixed mass.

The representation agrees with direct loop integrations
from light to heavy fields and reproduces the massless
poles and the cosmological-collider signal, including
its amplitude and phase. The method extends beyond
the triangle: the massive bubble closes on seven
functions, although its irreducible four-dimensional
block prevents the same single-line reduction~\EM{G}.

Although the all-mass identification with the
complete loop remains conjectural, it is
supported by independent numerical and
analytical checks; the boundary constants
have been identified numerically.
Our central finding is that the intricate
mass dependence of a cosmological loop
correlator can be captured by a compact
differential system built from Legendre
functions, without reducing the underlying
loop master integrals.

\textit{Acknowledgments}---We thank Sumit Banik and Andreas Rapakoulias for collaboration on related projects. 
The work of S.M.H. is supported by the Academic Research Sabbatical Program (ARSP) of the University of Regensburg. The authors gratefully acknowledge the computational and data resources provided by the Leibniz Supercomputing Centre (www.lrz.de).

\textit{Data availability}---SupMat~\cite{Supplement} and the ancillary files in \texttt{anc/} give the evaluator for Eq.~\eqref{eq:shape}, the residue matrices of Eq.~\eqref{eq:system}, the third and fourth triangle coefficients, and the numerical checks. They also give the bubble system and its first four mass corrections.
\bibliography{refs}

\clearpage
\onecolumngrid
\section*{End Matter}
\twocolumngrid

\emhead{A}{From an energy shift to a pole coefficient}For $\Re z>0$ the massive mode function has the representation~\cite{Belrhali:2026jqe,Grafe:2026dqn}
\begin{equation}
 \frac{K_\nu(z)}{K_{1/2}(z)}
 =1+\int_0^\infty R(\lambda)e^{-2\lambda z}\,\dd\lambda,
 \qquad R=\partial_\lambda P ,
\end{equation}
with $P$ from Eq.~\eqref{eq:line}. The unit term follows from $P(0)=1$. For $0<\delta<1$ the Mellin moment of $R$ can first be taken in the strip $0<\Re t<\min(1+\delta,2-\delta)$. Write $M(t)=\int_0^\infty\lambda^{t-1}R(\lambda)\,\dd\lambda$. The beta integral gives
\begin{equation}
 M(t)=-\frac{\delta(1-\delta)\Gamma(t)\Gamma(1+\delta-t)\Gamma(2-\delta-t)}
 {\Gamma(1+\delta)\Gamma(2-\delta)\Gamma(2-t)} .
\end{equation}
At the earlier end of the line the prescription $-R(-\lambda+\ii0)$ multiplies this moment by the mass-independent phase $-e^{-\ii\pi t}$. The Mellin transform of the shifted double pole is $(2\lambda Y)^{s-2}\Gamma(s)\Gamma(2-s)$, so the required moment has $t=s-1$. Its ratio to its coefficient of $\delta$ is Eq.~\eqref{eq:phi} at $z=2-s$, continued in the parameters. In the inverse transform a term $u^{a-1}$ corresponds to $s=1-a$. Differentiating with respect to $a$ produces the powers of $\log u$, which explains the argument $1+\partial_L$ in Eq.~\eqref{eq:poles}. This derivation holds for the shifted kernel at nonzero $Y$.

Write $\Delta_\pm=3/2\pm\nu$ for the two late-time dimensions and $\mathcal P=\Phi(\delta,1+\partial_L)P_1$ for the mass-dependent coefficient in Eq.~\eqref{eq:poles}. Differentiating Eq.~\eqref{eq:phi} at fixed $L$ gives its evolution in the mass,
\begin{equation}\label{eq:pole-evolution}
 \begin{aligned}
 \partial_\nu\mathcal P&=\mathcal K_\nu(\partial_L)\mathcal P,\\
 \mathcal K_\nu(a)&=\psi(\Delta_++a)-\psi(\Delta_-+a)-\pi\tan(\pi\nu).
 \end{aligned}
\end{equation}
Here $\psi=\Gamma'/\Gamma$. Only terms through $\partial_L^2$ act on the quadratic polynomial $\mathcal P$. Increasing the Mellin argument by one and using $\Gamma(z+1)=z\Gamma(z)$ gives
\begin{equation}\label{eq:pole-recursion}
 \Phi(\delta,z+1)=
 \left[1+\frac{\delta(1-\delta)}{z(z+1)}\right]\Phi(\delta,z).
\end{equation}
At $z=1+a$ the factor in brackets is the ratio of $a(a+3)+m^2/H^2$ to $a(a+3)+2$, the late-time wave operators at mass $m$ and at conformal coupling. Both relations follow exactly for a single shifted line. Their application to the loop uses the pole assumptions preceding Eq.~\eqref{eq:poles}.

\emhead{B}{What the boundary data fix}For the second coefficient write $C_2=\sum_j q_j f_j/d$ in the fixed basis of Ref.~\cite{Ahmed:2026xek}, with integer coefficients and a common denominator $d$. After imposing folded regularity and the exact edge function there are 49 affine directions. Splitting the complex pole constraints at thirteen ratios into real and imaginary parts gives 234 nonzero rows. The two poles together have numerical rank 41 at a relative singular-value cutoff of $10^{-20}$. Lattice reduction on the rounded rows selects the reference vector with denominator 12 and largest integer of magnitude 96. This explains how the finite search can succeed even with fewer independent linear conditions than unknowns. At third order, changing the single-pole relation leaves the fitted edge function accessible but changes the interior predictions. Dropping either zeta term, reversing both signs, or setting the pole to zero gives discrepancies of at least $1.8\times10^{-8}$ at the withheld scalene point.

\emhead{C}{Homogeneous line and forced vertex}Let $v=(P,J)^T$ and $\tilde v=(\Pt,\Jt)^T$, with $\Pt=P\log|\lambda|+O(\lambda)$ and $\Jt$ defined from $\Pt$ as in Eq.~\eqref{eq:line}. Both solve
\begin{align}
 \dd v&=\delta[N_0\,\dd\log|\lambda|+N_1\,\dd\log(1+\lambda)]v,\nonumber\\
 N_0&=\begin{pmatrix}0&1\\0&0\end{pmatrix},\qquad
 N_1=\begin{pmatrix}-1&-1\\1&1\end{pmatrix}.
\end{align}
The determinant obeys $\delta(P\Jt-J\Pt)=1$. The induced matrices acting on $(p^2,pj,j^2)^T$ are
\begin{equation}\label{eq:squares}
 S_0=\begin{pmatrix}0&2&0\\0&0&1\\0&0&0\end{pmatrix},\quad
 S_1=\begin{pmatrix}-2&-2&0\\1&0&-1\\0&2&2\end{pmatrix}.
\end{equation}
Write $\Omega(z)=\delta[S_0\,\dd\log|z|+S_1\,\dd\log(1+z)]$ and $e_3=(0,0,1)^T$. After shifting $V=(D,\tfrac12,0)^T+\widetilde V$, the vertex equation is $\dd\widetilde V=\Omega(\lambda)\widetilde V+\delta e_3\,\dd\log(1+\lambda)$. Transport the last unit vector by the homogeneous solutions. The determinant then gives the folded-regular integral
\begin{align}
 \widetilde V&=\alpha\Sigma(v)(\lambda)+\delta^3\int_0^\lambda
 \frac{\dd t}{1+t}\,\Sigma(K),\nonumber\\
 K&=\Pt(t)v(\lambda)-P(t)\tilde v(\lambda).\label{eq:vkernel}
\end{align}
At the edge only the regular homogeneous square survives. The other components of the integral behave regularly because powers of $\log t$ are integrable there.

For the quadrature-free formula set $b=\eta^2$. The line now obeys
\begin{equation}
 [\lambda(1+\lambda)p']'+[\delta(1-\delta)+b/(1+\lambda)]p=0.
\end{equation}
Put $a_+=\delta+\eta$, $a_-=1-\delta+\eta$ and $F(c;z)={}_2F_1(a_+,a_-;c;z)$. The required solutions are
\begin{align}
 P_b&=(1+\lambda)^\eta F(1;-\lambda),\nonumber\\
 R_\eta&=-\frac{\Gamma(a_+)\Gamma(a_-)}{\Gamma(1+2\eta)}
 (1+\lambda)^\eta F(1+2\eta;1+\lambda),\nonumber\\
 Q_b&=(R_\eta+R_{-\eta})/2 .\label{eq:deform}
\end{align}
One may start on $-1<\lambda<0$ and continue these combinations to the vertex. Differentiating the line equation in $b$ produces the source $-p/(1+\lambda)$. Its Green function gives the first component of Eq.~\eqref{eq:vkernel}. At the folded point the connection coefficient of $R_\eta$ contains $\psi(a_+)+\psi(a_-)-2\psi(1)$, whose second $\eta$ derivative supplies $2\alpha/\delta^3$ with Eq.~\eqref{eq:constants}. With this boundary value the first vertex component is
\begin{equation}\label{eq:order}
 V_1=D+\delta^3\left[P_b\,\partial_bQ_b-Q_b\,\partial_bP_b\right]_{b=0}.
\end{equation}
If $(A,B,C)^T=\widetilde V$, the other two components follow from $B=\lambda A+\lambda(1+\lambda)A'/(2\delta)$ and $C=\lambda(1+\lambda)B'/\delta-\lambda A$.

For direct numerical work set $y=1-x$ and $\widetilde V=\sum_{n\geq0}v_n y^n$. With $v_0=(\alpha,0,0)^T$ the same equation gives
\begin{align}
 (nI-\delta S_0)v_n&=[(n-1)I+\delta S_1]v_{n-1}+\delta e_3\delta_{n1},\nonumber\\
 H(x)&=-\sum_{n\geq1}\frac{y^n}{n}\sum_{m<n}(v_m)_1 .\label{eq:vseries}
\end{align}
The series converge for $0\leq y<1$ and give the edge primitive without another quadrature.

\emhead{D}{Pair transport and assembly}For $W^i$ let $a,b$ run over the ordered pairs $(j,k),(k,j)$ in sums denoted by $\sum_{ab}$. Set $g_1=0$, $g_2=V^j_2+V^k_2-\tfrac12$, $g_3=-g_2-V^j_3-V^k_3$. Subtracting $g$ cancels the explicit pole of the source at $y_i=0$. The shifted equation is $\dd(W^i-g)=\Omega(\Lambda_i)(W^i-g)+\rho$, with $\omega_a=\dd\log(y_b/x_a)$ and
\begin{align}
 \rho_1&=2\delta\sum_{ab}V^a_1\,\dd\log y_b-4s\,\dd\log(x_jx_k),\nonumber\\
 \rho_2&=-2\delta\sum_{ab}(V^a_1+V^a_2)\omega_a,\nonumber\\
 \rho_3&=2\delta\sum_{ab}(V^a_1+2V^a_2-V^b_3)\omega_a.\label{eq:rho}
\end{align}
The folded residue sets $(W^i-g)_{2,3}=0$ on the edge. There $x_j+x_k=1$ and $\dd W^i_1=2\delta\sum_{ab}(V^a_1-D)\,\dd\log x_a$, fixing the edge value of the first component. Take the path $\Gamma$ from $x_j=1-x_k$ to its final value at fixed $x_k$. With $H$ from Eq.~\eqref{eq:vseries}, the pair is
\begin{align}
 B_i&=w_0+2\delta[H(1-x_k)+H(x_k)],\nonumber\\
 W^i&=g+B_i\Sigma(v)(\Lambda_i)
       +\int_\Gamma U^{(2)}(\Lambda_i,\Lambda')\,\rho'.\label{eq:pair}
\end{align}
The prime denotes the point along the path. For $T=(v,\tilde v)$ the line transport is $U(z,z')=T(z)T(z')^{-1}$, and $U^{(2)}\Sigma(q)=\Sigma(Uq)$ specifies its entire action by linearity. The remaining endpoint logarithms in the integrand are integrable.

To finish Eq.~\eqref{eq:shape} use, for each cyclic $(i,j,k)$,
\begin{align}
 N_i&=-\tfrac14+\tfrac12(V^j_2+V^j_3+V^k_2+V^k_3+W^i_3),\nonumber\\
 M_{jk}&=-N_i-\tfrac12 W^i_1-W^i_2,\nonumber\\
 F_i&=-(V^i_1+2V^i_2+2V^i_3)-V^j_3-V^k_3\nonumber\\
    &\quad -(W^j_2+W^j_3)-(W^k_2+W^k_3).\label{eq:assemble}
\end{align}
The ancillary evaluator in \texttt{anc/} uses Eqs.~\eqref{eq:vseries}--\eqref{eq:assemble}. At $\delta=0$ the apparent singularity in Eq.~\eqref{eq:shape} is removable. There the even numerators divided by $\delta^2$ tend to $M_{jk}^{(2)}=\log x_j\log x_k$ and $N_i^{(2)}=A_j^{(2)}+A_k^{(2)}-M_{jk}^{(2)}$, with $A_i^{(2)}=\pi^2/12-\mathrm{Li}_2(y_i)$, and the odd term vanishes.

\emhead{E}{Normalization of the soft signal}For $k_1=k_2$ set $k_{12}=k_1+k_2$ and $z=\pm\ii\mu$. The leading term of $\C_{\rm sig}/(k_1k_2k_3)$ from Eq.~\eqref{eq:signal} has coefficient $8\,4^{2z}\mathcal A(\tfrac12+z)$ multiplying $k_{12}^{-6}(k_3/2k_{12})^{2z}$. In the convention of Ref.~\cite{Qin:2026yuo} the coefficient of that same power is
\begin{equation}\label{eq:independent}
 \frac{\operatorname{sech}(\pi\mu)}{16\pi}\,\frac{2+z}{3+2z}
 \frac{\Gamma(\tfrac32+z)^2\Gamma(-z)}{\Gamma(2+z)} .
\end{equation}
Gamma duplication and reflection give the ratio $-64\pi^2$ for either branch. This is precisely the conversion of Eq.~\eqref{eq:norm} for a vertex $\tfrac12a^3\phi'\sigma^2$, which corresponds to $c|\dot\phi_0|/\Lambda^2=\tfrac14$ in our convention. Beyond the leading term, put $R=2k_3/k_{12}$, so that $t=R/(1+R/2)$ and $e_1=k_{12}(1+R/2)$. The correction linear in $R$ then cancels in $k_{12}^3\C_{\rm sig}$ at fixed $(k_1-k_2)/k_3$, consistent with the vanishing of the odd orders of the signal series of Ref.~\cite{McCune:2026mem} for equal masses.

\emhead{F}{Extracting the massless-pole coefficients}The fourth-order pole makes $F(q)=q^4\C(k;3/2-q)$ finite at $q=0$. Write $p_3=\sum_i k_i^3$, $e_2=\sum_{i<j}k_i k_j$ and $e_3=k_1k_2k_3$. The two coefficients from the loop~\cite{Ahmed:2026xek} are
\begin{equation}\label{eq:light}
\begin{aligned}
 F(0)&=a_4=\frac{p_3}{4e_3^2},\qquad F'(0)=a_3,\\
 -2e_3^2 a_3&=\sum_i k_i^3\log\frac{e_1^2 k_i}{e_3}
 +2(1-\log 2)p_3\\
 &\quad -2(e_1e_2-4e_3).
\end{aligned}
\end{equation}
To test these coefficients, evaluate the solution at $q=h,2h,3h$ with the momenta held fixed. If $F_j=F(jh)$, the quadratic through the three points gives
\begin{align}
 F(0)&=3F_1-3F_2+F_3+O(h^3),\nonumber\\
 F'(0)&=(-5F_1+8F_2-3F_3)/(2h)+O(h^2).
\end{align}
The two left sides are $a_4$ and $a_3$, respectively. Halving $h$ from $10^{-7}$ to $5\times10^{-8}$ reduces the intercept error by a factor of eight and the slope error by four to the quoted precision. Table~\ref{tab:checks} uses the finer step. This comparison tests the solution against the analytic late-time and soft regions of the original integral at nonzero total energy.

\emhead{G}{The massive bubble}
The steps that led to Eq.~\eqref{eq:system} apply to the time-ordered bubble $B(x;\nu)$ of two massive lines between two vertices of equal external energy, where $x\leq1$ is the ratio of the exchanged momentum to that energy. The mass corrections to $\Delta B=B(x;\nu)-B(x;\tfrac12)$ close on seven functions with the letters $x$ and $1\pm x$, and
\begin{equation}\label{eq:bubble}
 \frac{\Delta B}{4\pi}=\frac{(1-2\delta)X_B}{\delta^2x}+\frac{C_B}{\delta}
 +\frac{e_-}{1-x}+\frac{e_++2s_B}{1+x}.
\end{equation}
Here $X_B,C_B,e_\pm$ are four of the functions, and $s_B=\tfrac18[1-2\pi\delta/\sin(2\pi\delta)]$ is the source of their system. SupMat~\cite{Supplement} gives the boundary conditions and the comparison with direct integration.

\ifappendSM
\clearpage
\onecolumngrid
\section*{Supplemental Material}
\setcounter{equation}{0}\setcounter{figure}{0}\setcounter{table}{0}
\renewcommand{\theequation}{S\arabic{equation}}\renewcommand{\theHequation}{S\arabic{equation}}
\renewcommand{\thefigure}{S\arabic{figure}}\renewcommand{\theHfigure}{S\arabic{figure}}
\renewcommand{\thetable}{S\arabic{table}}\renewcommand{\theHtable}{S\arabic{table}}
\makeatletter\global\let\@arstrut\SMsavedarstrut\makeatother
\begingroup
\def\title#1{}\def\author#1{}\def\affiliation#1{}\def\date#1{}\def\maketitle{}\def\bibliography#1{}%
\title{Supplemental Material for\texorpdfstring{\\}{ }A Legendre Representation of the Massive Cosmological Triangle}
\author{Taushif Ahmed}
\author{Syed Mehedi Hasan}
\affiliation{Institute for Theoretical Physics, University of Regensburg, 93040 Regensburg, Germany}
\date{}
\maketitle
\section{Continuation and reconstruction}\label{sm:S1}
In units of $k_3$ the continued energy is $u=e_1/k_3$ and its logarithm is $L=\log u$. We transport the known coefficients~\cite{Ahmed:2026xek} at fixed $k_2/k_3=r$. The contour in Fig.~\ref{fig:continuation} fixes the branches for every permutation. The standard transport used 160 bits and 24 chords. At $r=1/2$ a 200-bit calculation with 32 chords and matching point $u_0=1/16$ instead of $1/8$ changes the coefficients through the finite part by at most $7.01\times10^{-44}$. Taking the lower path conjugates the coefficients. Across thirteen ratios the largest double-pole residual for $C_1,C_2$ was $2.69\times10^{-44}$ and the largest absolute difference in the predicted $P_2$ coefficients was $1.06\times10^{-43}$.

\begin{figure}[htbp]
\centering
\begin{tikzpicture}[x=2.6cm,y=2.05cm,font=\scriptsize,>=Stealth]
 \path[use as bounding box] (-.12,-.49) rectangle (2.94,1.53);
 \draw[->,black!65] (-.08,0)--(2.87,0) node[right] {$\operatorname{Re}u$};
 \draw[->,black!65] (0,-.05)--(0,1.43) node[above right] {$\operatorname{Im}u$};
 \draw[blue!65!black,thick,postaction={decorate},decoration={markings,mark=at position .48 with {\arrow{Stealth}}}]
 (2.5,0) arc[start angle=0,end angle=180,x radius=3.0875cm,y radius=2.434375cm];
 \draw[red!65!black,thick,->] (.125,.0)--(0,0);
 \fill (0,0) circle (1.4pt);
 \fill[blue!65!black] (.125,0) circle (1.4pt);
 \fill[blue!65!black] (2.5,0) circle (1.4pt);
 \draw[gray!70,thick] (.975,-.025)--(1.025,.025) (.975,.025)--(1.025,-.025);
 \draw[gray!70,thick] (1.975,-.025)--(2.025,.025) (1.975,.025)--(2.025,-.025);
 \draw[orange!85!black,fill=white,thick] (1.5,0) circle (2pt);
 \node[below left] at (0,-.03) {$0$};
 \node[below right] at (.125,-.03) {$u_0=1/8$};
 \node[below] at (1,-.03) {$h_2=0$};
 \node[below] at (1.5,-.03) {$k_1=0$};
 \node[below] at (2,-.03) {$h_3=0$};
 \node[below right] at (2.5,-.03) {$u_s=5/2$};
 \node[text=blue!65!black,fill=white,inner sep=1pt] at (1.37,1.21) {upper sheet};
 \node[anchor=west,text=red!65!black] at (.05,-.39) {local series $\longrightarrow\ u=0$};
\end{tikzpicture}
\caption{Continuation in the total energy at $r=1/2$. The upper arc runs from the physical point $u_s=5/2$ to $u_0=1/8$, where we match to the series about $u=0$. The crosses mark folded configurations and the open circle marks a soft external leg.}
\label{fig:continuation}
\end{figure}
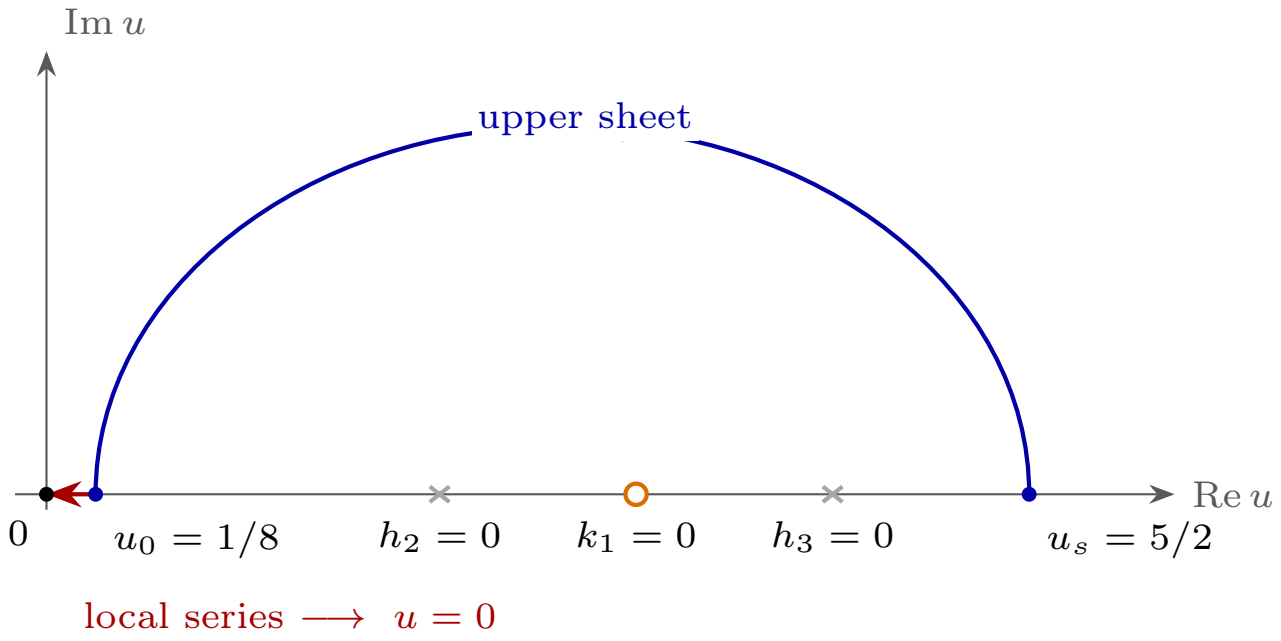

The End Matter of the Letter derives the mass multiplier for a single shift~\EM{A}. Its expansion
\begin{equation}
 \Phi(\delta,z)=\delta-\delta^2/z+\delta^3[\psi'(z)-\zeta_2]+O(\delta^4)
\end{equation}
gives the second- and third-order single poles upon setting $z=1+\partial_L$. Table~\ref{tab:threshold} gives the input polynomial at the momenta used in the reconstruction. In the basis $P_1=A_0+A_1L+A_2L^2/2$, the prediction for $P_3$ is $-2\zeta_3(A_1+A_2L)+3\zeta_4 A_2$. The constant and linear terms thus test different combinations of the input data.

\begin{center}\small
\begin{longtable}{ccrrr}
\caption{Single pole of the first mass correction on the upper sheet. The entries multiply $1,L,L^2/2$ respectively and are rounded for display.}\label{tab:threshold}\\
\toprule $r$ & Part & $A_0$ & $A_1$ & $A_2$\\\midrule\endfirsthead
\toprule $r$ & Part & $A_0$ & $A_1$ & $A_2$\\\midrule\endhead
\bottomrule\endfoot
\csname @@input\endcsname data/threshold.tex
\end{longtable}
\end{center}

\section{Independent data for the second and third coefficients}\label{sm:S2}
At second order the 364 basis columns of Ref.~\cite{Ahmed:2026xek} carry integer numerators and a common denominator. Folded regularity and the exact edge function leave 49 affine directions. At thirteen threshold ratios the double- and single-pole constraints give 234 nonzero real rows. Scaling each normalized row by $10^{38}$ and rounding gives an integer search with height 96 and denominator 12 for the recovered vector. Its largest rounded residual is 29. Dropping both derivative terms in $P_2$ gives height 15420 and residual 1592. The recovered vector equals the published one in the prescribed basis. Table~\ref{tab:held} tests it on interior points excluded from this fit.

\begin{center}\small
\begin{longtable}{ccrc}
\caption{Second correction at held-out momenta. The relative discrepancy uses the rounded reference convention for the reconstruction.}\label{tab:held}\\
\toprule $k_1/k_3$ & $k_2/k_3$ & $C_2$ at $k_3=1$ & Relative discrepancy\\\midrule\endfirsthead
\toprule $k_1/k_3$ & $k_2/k_3$ & $C_2$ at $k_3=1$ & Relative discrepancy\\\midrule\endhead
\bottomrule\endfoot
\csname @@input\endcsname data/held_out.tex
\end{longtable}\end{center}

At third order the edge function $C_3(r,1-r,1)$ was fitted to folded values with 24--26 digits. Its numerator is a sum of 53 terms in harmonic polylogarithms, and its denominator is $r^2(1-r)^2$. The predicted single pole gives 37 exact linear relations, found at ten ratios and verified at the other three. With the soft logarithms, edge constants and last-entry restriction, the remaining 19 directions vanish on all edges and have no total-energy pole. The four training values in Table~\ref{tab:c3} select the candidate of denominator 180 and height 8640. The isosceles prediction was used in a subsequent fit. Eighteen new edge values also agreed at their respective precisions. Dropping either zeta term in the single pole, reversing both signs, or setting the pole to zero changes the best candidates and gives absolute discrepancies between $1.8\times10^{-8}$ and $9.6\times10^{-8}$ at the held-out scalene point.

\needspace{14\baselineskip}
\begin{center}\small
\begin{longtable}{clccl}
\caption{Third correction from direct integration. The absolute differences use the values before display rounding.}\label{tab:c3}\\
\toprule $(k_1,k_2,k_3)$ & $C_3$ & Digits & Absolute discrepancy & Role\\\midrule\endfirsthead
\toprule $(k_1,k_2,k_3)$ & $C_3$ & Digits & Absolute discrepancy & Role\\\midrule\endhead
\bottomrule\endfoot
\csname @@input\endcsname data/c3_interior.tex
\end{longtable}\end{center}

\section{From the iterated integrals to the residue matrices}\label{sm:S3}
The rational prefactors at even orders multiply $N_i$ and $M_{jk}$, and those at odd orders multiply $F_i$. At order $n$ the associated pure functions have weight $n+2$. Removing last entries from the symbols of the four orders leaves dimensions 3 at weight one and 9 at each of weights two, three and four. The integrable symbol space with first entry $x_i$ has dimensions 9, 28 and 90 at the latter three weights. To find the matrices, compare the even numerators and derivatives of the odd numerators at their two known weights simultaneously. The joint rank of the 27 even elements is nine, and that of the 162 derived odd elements is nine. Replacing the third-order symbols by permutations with altered momentum assignments or by products of lower functions raises the even rank to between 17 and 24.

In the ordered basis
\[
 f=(A_1,A_2,A_3,S_{12},S_{13},S_{23},Q_1,Q_2,Q_3,\mathbf1,
     P_1,P_2,P_3,F_1,F_2,F_3,T_1,T_2,T_3)^T
\]
the weight-one parts of $P_a$ are $\log x_a$. The weight-two parts of $A_a,S_{ab},Q_a$ are $-\mathrm{Li}_2(y_a)+\pi^2/12$, $\log x_a\log x_b$ and $\tfrac12\log^2x_a+\pi^2/24$. The symbols $P_a$ here denote components of $f$ and $P_n(L;r)$ in the continuation denote single-pole polynomials. The six matrices $A_L$ are printed in full \hyperref[sm:S9]{at the end of this Supplement}. Each $E_a$ has the single entry 1 in row $Q_a$, column $\mathbf1$. In this basis $M_{jk}=S_{jk}$ and $N_i=A_j+A_k-S_{jk}$. Substituting the transformation in Table~\ref{tab:basis} into the residue matrices gives the vertex and pair equations of the End Matter.

\begin{center}\small
\begin{longtable}{ll}
\caption{Change of basis. The constant component equals one at every mass.}\label{tab:basis}\\
\toprule Component & Combination of the original functions\\\midrule\endfirsthead
\toprule Component & Combination of the original functions\\\midrule\endhead
\bottomrule\endfoot
\csname @@input\endcsname data/basis.tex
\end{longtable}\end{center}

The three $A_{x_a}$ commute. In the displayed change of basis, each vertex block has residues $S_x=-(S_0+S_1)$ on $x_i$ and $S_0$ on $y_i$. A pair has $S_x$ on $x_j,x_k$, $S_0$ on $y_i$ and $S_1$ on $y_j,y_k$. Indeed $1+\Lambda_i=y_jy_k/(x_jx_k)$, so these contributions are the pullback of the same two line residues. In this basis each $A_x$ has 20 nonzero entries and each $A_y$ has 51. There is no mixing between distinct triples of the same layer.

\section{Couplings, folded regularity and the two constants}\label{sm:S4}
Table~\ref{tab:couplings} gives the off-diagonal entries for a representative vertex and pair. In addition the source $s\,\dd\log x_a$ feeds $V^a$ along $(-4,2,0)^T$ and each pair containing $a$ along $(-4,2,-2)^T$. Removing the explicit $y_i$ residue of the pair by the shift $g$ of~\EM{D} gives the three components of $\rho$. The homogeneous transport depends only on $\Lambda_i$, and the regular value of the shifted pair on its edge is $(B_i,0,0)^T$. Variation of constants gives the pair formula, Eq.~(D2) of the Letter.

\begin{center}\small
\begin{longtable}{lll}
\caption{Sources from lower layers. Entries multiply $\delta\,\dd\log L$. Momentum permutations give all other rows.}\label{tab:couplings}\\
\toprule Component differentiated & $L$ & Coefficient\\\midrule\endfirsthead
\toprule Component differentiated & $L$ & Coefficient\\\midrule\endhead
\bottomrule\endfoot
\csname @@input\endcsname data/couplings.tex
\end{longtable}\end{center}

At fixed diagonal blocks, integrability restricts the logarithmic one-form coupling two blocks. Modulo changes of basis the space of couplings of a pair to either of its own vertices has dimension one. The space for the third vertex has dimension zero, as does that for couplings between distinct vertices. A vertex and a pair each admit three independent couplings to the constant. In the vertex equation the shift $(D,1/2,0)^T$ leaves only $\delta(0,0,1)^T\dd\log(1+\lambda)$. If $v$ and $\tilde v$ are the two line solutions, the determinant fixes the three coefficients in the variation of the symmetric square. Their derivatives are proportional to $(\Pt^2,-2P\Pt,P^2)\delta^3/(1+\lambda)$, with the mixed product normalized by polarization. This yields the kernel in the End Matter.

For a numerical determination of the edge data, start at $k=(2,1,1)$ with $A_{y_1}f=0$, impose $k_2\leftrightarrow k_3$ symmetry and set the constant to one. The remaining six coefficients are fixed by imposing $k_1\leftrightarrow k_2$ symmetry after transport to $x_1=x_2=3/4$. The first vertex component at the starting edge gives $D+\alpha$. Its expansion starts with $-1-6\zeta_3\delta^3-20\zeta_5\delta^5$. The pair component at the same point gives $w_0=W^1_1-4\delta H(1/2)$. High-precision values suggest
\[
 w_0=-1-2\zeta_2\delta^2-11\zeta_4\delta^4-(31\zeta_6+8\zeta_3^2)\delta^6
       -(\tfrac{205}{3}\zeta_8+32\zeta_3\zeta_5)\delta^8+\cdots.
\]
Summing the single-zeta terms as $-[1+(\pi\delta/\sin\pi\delta)^4]/2$ and the products as $-D^2/2$ gives the proposed $w_0$. This identification and the one for $\alpha$ were tested against independently matched boundary data.

\begin{center}
\begin{tabular}{llc}
\toprule Quantity & Sampled $\delta$ & Largest absolute difference\\\midrule
$D+\alpha$ & $0.3,-0.2,1/2-\ii$ & $<10^{-18}$\\
$w_0$ & $0.02,0.04,\ldots,0.32$ & $1.7\times10^{-44}$\\
$w_0$ & $\pm0.4,1/2-\ii$ & $2.5\times10^{-28}$\\\bottomrule
\end{tabular}\end{center}

\section{Checks on the expansion and explicit coefficient tables}\label{sm:S5}
The closed solution, Eq.~(10) of the Letter, agrees with an independent series solution of the system, started at the folded point $(2,1,1)$ and fixed by exchange symmetry at a second point, in nine cases with real and imaginary $\nu$; the largest relative difference is $5.7\times10^{-28}$ (Table~\ref{tab:closed}).

With all constants retained, the regular system gives the 514 terms of the even $C_2$ numerators and the 2914 terms of the proposed $C_3$ numerator term by term. At the next order it predicts a weight-six correction. Table~\ref{tab:values} gives higher coefficients from the system. Table~\ref{tab:direct} uses a different calculation, the discrete Fourier transform of direct integrations with massive mode functions at sixteen points on $|\nu-1/2|=0.3$~\cite{Ahmed:2026xek}. Its differences at the known lower orders provide an empirical measure of its numerical accuracy. The fifth coefficient was used to infer the $-4\zeta_5\delta^6$ source term.

\begin{center}\small
\begin{longtable}{crrr}
\caption{Taylor coefficients predicted by the system.}\label{tab:values}\\
\toprule $n$ & $C_n(1,1,1)$ & $C_n(1,1.2,0.9)$ & $C_n(1,0.8,0.6)$\\\midrule\endfirsthead
\toprule $n$ & $C_n(1,1,1)$ & $C_n(1,1.2,0.9)$ & $C_n(1,0.8,0.6)$\\\midrule\endhead
\bottomrule\endfoot
\csname @@input\endcsname data/system_values.tex
\end{longtable}
\begin{longtable}{crcrcrc}
\caption{Direct coefficients and signed differences (direct minus system).}\label{tab:direct}\\
\toprule & \multicolumn{2}{c}{$(1,1.2,0.9)$} & \multicolumn{2}{c}{$(1,1,1)$} & \multicolumn{2}{c}{$(1,0.8,0.6)$}\\
$n$ & Direct & Difference & Direct & Difference & Direct & Difference\\\midrule\endfirsthead
\toprule & \multicolumn{2}{c}{$(1,1.2,0.9)$} & \multicolumn{2}{c}{$(1,1,1)$} & \multicolumn{2}{c}{$(1,0.8,0.6)$}\\
$n$ & Direct & Difference & Direct & Difference & Direct & Difference\\\midrule\endhead
\bottomrule\endfoot
\csname @@input\endcsname data/system_direct.tex
\end{longtable}
\end{center}

The ancillary data table \texttt{anc/coefficients.tsv} records the exact iterated-integral expansions independently of the finite-mass evaluator. The field \texttt{numerator} identifies $F^{(5)},N^{(6)},M^{(6)}$. Each row is the rational coefficient times the indicated powers of $\log2,\pi^2,\zeta_3,\mathrm{Li}_4(1/2),\zeta_5,\mathrm{Li}_5(1/2),\mathrm{Li}_6(1/2),U$, times $G(s_{i_1},\ldots,s_{i_n};1)$ for its index word. A dash denotes the empty word and $U=\sum_{n>m>0}(-1)^{n+m}/(n^5m)$. For numerator arguments $(p,q)$ the six indices, in order from zero, are
\[
 \left(\frac2{2-p},\frac1{1-q},\frac4{3-p-q},0,\frac2{1-p+q},\frac2{3-p-q}\right).
\]
Our convention is $G(a,w;z)=\int_0^z G(w;t)\dd t/(t-a)$ with $G(\varnothing;z)=1$ and $G(0^n;z)=\log^n(z)/n!$. Words containing an infinite index vanish. For each cyclic $(i,j,k)$ the third correction contributes $F^{(5)}(k_i/k_k,k_j/k_k)/(e_1h_jh_k)$. In the tabulated fourth correction the symmetric pair prefactor has been split into partial fractions,
\[
 C_4=-\sum_i\frac{2k_i N^{(6)}(k_i/k_k,k_j/k_k)}{(e_1h_i)^2}
       +\sum_{i\ne j}\frac{M^{(6)}(k_i/k_j,k_l/k_j)}{h_i^2h_j},\qquad l\notin\{i,j\}.
\]
The $N^{(6)}$ and $M^{(6)}$ sums have 2858 and 2416 terms respectively. The table uses the same conventions at every interior triangle.

\section{Fixed-mass and continued-pole comparisons}\label{sm:S6}
Table~\ref{tab:finite} compares the series solution of the system with the direct Bessel-function integration~\cite{Ahmed:2026xek}. The columns headed by $\C$ give the system values. For $\nu=\ii\mu$ the direct integration loses accuracy at large $\mu$. Its finer time grid was used for $\mu=3,4$ at the equilateral point. The direct result there at $\mu=6$ has the wrong sign and is omitted. The large-mass limiting form is $-H^2/(m^2 e_1^3)$~\cite{Ahmed:2026xek}. At the equilateral point the ratio of the system result to this limit is 1.0855 at $\mu=6$ and 1.0075 at $\mu=20$. Table~\ref{tab:law} gives the separate test of the continued single pole at each order.

\begin{center}\small
\begin{longtable}{crcrc}
\caption{Fixed-mass comparisons at two shapes. Empty cells denote unreported integrations. Differences are relative.}\label{tab:finite}\\
\toprule $\nu$ & $\C(1,1,1)$ & Difference & $\C(1,1.2,0.9)$ & Difference\\\midrule\endfirsthead
\toprule $\nu$ & $\C(1,1,1)$ & Difference & $\C(1,1.2,0.9)$ & Difference\\\midrule\endhead
\bottomrule\endfoot
\csname @@input\endcsname data/system_finite.tex
\end{longtable}
\begin{longtable}{cccccc}
\caption{Continuation of the system to $u=0$. Absolute coefficient residuals in the double pole (at $r=1/2$) and in the single-pole law. The last column removes $-6\zeta_7\delta^8$ from the source at $r=1/2$.}\label{tab:law}\\
\toprule $n$ & $\max|P_n|$ & Double pole & Law at $r=1/2$ & Law at $r=3/2$ & Omitted term\\\midrule\endfirsthead
\toprule $n$ & $\max|P_n|$ & Double pole & Law at $r=1/2$ & Law at $r=3/2$ & Omitted term\\\midrule\endhead
\bottomrule\endfoot
\csname @@input\endcsname data/system_law.tex
\end{longtable}
\end{center}

\section{Massless-pole coefficients at fixed physical momenta}\label{sm:S7}
Let $q=3/2-\nu$ and $F(q)=q^4\C(k;3/2-q)$. The two coefficients obtained from the loop~\cite{Ahmed:2026xek} are
\begin{equation}\label{eq:lightSUP}
 F(0)=\frac{p_3}{4e_3^2},\qquad F'(0)=-\frac{\sum_i k_i^3\log(e_1^2 k_i/e_3)+2(1-\log2)p_3-2(e_1e_2-4e_3)}{2e_3^2}.
\end{equation}
The numerical extraction uses only the public shape evaluator at positive $q$. For $F_j=F(jh)$ a quadratic extrapolation gives $a_4^{\rm num}=3F_1-3F_2+F_3$ and $a_3^{\rm num}=(-5F_1+8F_2-3F_3)/(2h)$. These have errors of order $h^3$ and $h^2$ respectively. We call \texttt{shape} with \texttt{digits=27}, forming the input masses and extrapolating with 55 decimal digits. Halving $h$ from $10^{-7}$ to $5\times10^{-8}$ reduces the differences from the analytic intercept and slope by factors of approximately eight and four. Table~\ref{tab:light} gives the finer-grid result.

\begin{center}\small
\begin{longtable}{crrrr}
\caption{Coefficients from the fixed-mass representation, and relative differences from the analytic loop coefficients. Differences use the values before display rounding.}\label{tab:light}\\
\toprule $(k_1,k_2,k_3)$ & $a_4^{\rm num}$ & Relative difference & $a_3^{\rm num}$ & Relative difference\\\midrule\endfirsthead
\toprule $(k_1,k_2,k_3)$ & $a_4^{\rm num}$ & Relative difference & $a_3^{\rm num}$ & Relative difference\\\midrule\endhead
\bottomrule\endfoot
$(1,1.2,0.9)$ & 0.740955075445816 & $1.34\times10^{-20}$ & 0.4971347275906 & $7.34\times10^{-13}$\\
$(1,1,1)$ & 0.750000000000000 & $1.53\times10^{-20}$ & 0.7836046756751 & $5.36\times10^{-13}$\\
$(1,0.8,0.6)$ & 1.875000000000000 & $1.06\times10^{-20}$ & 0.1175907078722 & $6.19\times10^{-12}$\\
\end{longtable}
\end{center}
For the mass-reflection check in the Letter, both signs of $\nu$ were evaluated directly in the line and pair equations at $(1,1.2,0.9)$ for $|\nu|=0.3,0.8,1.2$. This check bypasses the evaluator's convention of mapping real $\nu$ to $|\nu|$.

\section{Closed solution and the squeezed signal}\label{sm:S8}
The comparison in Table~\ref{tab:closed} tests the evaluation of the equations at fixed mass. The reference solution was obtained by folded-point matching in the original basis. In a separate vertex check the quadrature and exponent-derivative formulas for $V_1-D$ agreed within $4\times10^{-30}$ at $\lambda=-0.15,-0.4,-0.7$ for the same three masses. At negative arguments both independent line solutions can be taken real for a real mass parameter.

\begin{center}\small
\begin{longtable}{clcc}
\caption{Closed representation against the matched series solution. The last column takes the largest absolute difference of the nineteen components.}\label{tab:closed}\\
\toprule $\delta$ & $(k_1,k_2,k_3)$ & Relative difference of $\C$ & Component difference\\\midrule\endfirsthead
\toprule $\delta$ & $(k_1,k_2,k_3)$ & Relative difference of $\C$ & Component difference\\\midrule\endhead
\bottomrule\endfoot
\csname @@input\endcsname data/closed_tests.tex
\end{longtable}
\end{center}

Along the ray $x_3=t$, $y_1=t(1-c)/2$, $y_2=t(1+c)/2$ with $c=(k_1-k_2)/k_3$ fixed in the interior, the residue governing the soft limit is the sum of the three residues of $x_3,y_1,y_2$. The $W^1,W^2$ diagonal blocks cancel since $S_x+S_0+S_1=0$. The $V^1,V^2,W^3$ blocks are nilpotent. Only $V^3$ has nonzero exponents, so at generic mass the two nonzero eigenvalues $\pm2\delta$ are simple and zero has multiplicity seventeen. The connection of the soft line to infinity gives the coefficients of $t^{2\delta}$ in $V^3_1$ and $t^{-2\delta}$ in $V^3_3$,
\begin{equation}
 b_+=-\frac{(\pi\delta)^3\cos\pi\delta}{\sin^3\pi\delta}
 \frac{\Gamma(1-2\delta)^2}{\Gamma(1-\delta)^4},\qquad
 b_-=\frac{\pi^3\delta\cos\pi\delta}{\sin^3\pi\delta}
 \frac{\Gamma(2\delta)^2}{\Gamma(\delta)^4}.
\end{equation}
In $e_1^3\C$ the first coefficient is multiplied by $(3+2\delta)/[\delta(1+\delta)(1+2\delta)]$ to give $\mathcal A(\delta)$. The leading terms of the second mode cancel until $t^{2-2\delta}$. The rational coefficients of that branch transform by $\delta\mapsto1-\delta$. In the first branch the relative correction is $(3/2+\delta)t$. For equal hard momenta, set $R=2k_3/k_{12}$. Since $t=R/(1+R/2)$ and $e_1=k_{12}(1+R/2)$, the term linear in $R$ cancels in $k_{12}^3\C_{\rm sig}$ after the leading power is factored out. The leading coefficient agrees branch by branch with the direct signal~\cite{Qin:2026yuo} as shown in the End Matter. At coincident exponents the combined expression requires a mass limit.

\subsection{Scope of the block reduction}
For the time-ordered bubble with two equal external energies $X$ and momentum transfer $k_s$, put $x=k_s/X$. Subtracting the conformal value removes a mass-independent divergence. The derivatives of the first three corrections to $B(x;\nu)-B(x;1/2)$ close on seven functions with letters $x,1-x,1+x$. In terms of $\delta$ the scalar source in the system is $[1-2\pi\delta/\sin(2\pi\delta)]/8$. The system built from the first three orders recovers 183 terms at the fourth order up to two constants. Including the fourth order gives 364 terms at the fifth order up to two constants. The coefficients used for comparison come from iterated integration of the bubble.

Explicitly, the seven functions are the constant $u=1$ and $(e_-,e_+,p,q,X_B,C_B)$. With $\lambda=(1-x)/(2x)$ and the forms $\ell_0=\delta\,\dd\log\lambda$, $\ell_1=\delta\,\dd\log(1+\lambda)$, $\ell_h=\delta\,\dd\log(1+2\lambda)$, they obey
\begin{align}
 \dd e_-&=-p\,\ell_1+(\tfrac12p-q)\,\ell_h, &
 \dd e_+&=2q\,\ell_0+(\tfrac12p-q)\,\ell_h,\nonumber\\
 \dd p&=u\,\ell_h+(4e_+-8e_-)\,\ell_0+(4e_++8s_Bu)\,\ell_1, &
 \dd q&=u\,(\ell_1-\tfrac12\ell_h)-2e_-\,\ell_0+(4e_+-2e_-+4s_Bu)\,\ell_1,\nonumber\\
 \dd X_B&=-\tfrac12(e_-+e_+)(\ell_1-\ell_0), &
 \dd C_B&=\tfrac12(e_--e_+)(\ell_1-\ell_0),
\end{align}
with $s_B=[1-2\pi\delta/\sin(2\pi\delta)]/8$, and Eq.~(G1) of the Letter expresses the bubble through $X_B$, $C_B$, and $e_\pm$~\EM{G}. The letters are $\dd\log\lambda=\dd\log(1-x)-\dd\log x$, $\dd\log(1+\lambda)=\dd\log(1+x)-\dd\log x$, and $\dd\log(1+2\lambda)=-\dd\log x$. In the ancillary files $X_B$ and $C_B$ are called $X$ and $C$.

Folded regularity at $x=1$ requires $e_-=e_+=q=0$ there, and the absence of a pole $1/x$ at $x=0$ fixes $X_B(1)$. The phases of the two soft powers at $x=0$ fix $p(1)$, whose imaginary part is numerically $(\pi\delta)^3/\sin^2(\pi\delta)$ for real $\delta$. These conditions give the boundary data up to the additive constant $C_B(1)$. With that constant taken from $x=1/3$, the derivative $\partial_x\{x[B(x;\nu)-B(x;1/2)]/(4\pi)\}$ agrees with direct evaluation at seven other momenta. The largest relative discrepancies are $9.8\times10^{-14}$ at $\nu=0.4$, $6.5\times10^{-13}$ at $\nu=\ii$, and $8.2\times10^{-11}$ at $\nu=2\ii$. The four active homogeneous functions have an irreducible block with exponents $0,0,\pm4\delta$ at $x=0$ and a single nilpotent block of size four at either folded divisor $x=\pm1$. The differential system from integration by parts contains these exponents modulo integers among those of its master integrals~\cite{Chen:2026dqp,Chen:2026vll}.

Writing $B(x;\nu)-B(x;1/2)=\sum_{n\geq1}\delta^nB_n(x)$, the ancillary file \texttt{anc/bubble.m} gives $xB_n(x)/(4\pi)$ in multiple polylogarithms for $n=1,\ldots,4$. The file \texttt{anc/bubble.py} evaluates the derivative used above and compares it with the direct values at $\nu=\ii$.

\bibliography{refs}

\clearpage
\section{Full residue matrices}\label{sm:S9}
The arrays below are $4A_L$ in the order of $f$ specified above. Dots are exact zeros. The lines separate the ten even entries (including $\mathbf1$) from the nine odd entries. Divide by four and add $sE_a$ to the coefficient of $\dd\log x_a$ after multiplying $A_{x_a}$ by $\delta$. Each matrix acts on the column vector from the left.
The common order of rows and columns is
\[
 (A_1,A_2,A_3,S_{12},S_{13},S_{23},Q_1,Q_2,Q_3,\mathbf1\mid P_1,P_2,P_3,F_1,F_2,F_3,T_1,T_2,T_3).
\]
\subsection*{\texorpdfstring{Residues at $x_1$ and $y_1$}{Residues at x1 and y1}}
\begingroup\small\setlength{\arraycolsep}{3.2pt}\renewcommand{\arraystretch}{0.99}
\[4A_{x_1}=\left(\begin{array}{@{}*{10}{r}|*{9}{r}@{}}
\cdot & \cdot & \cdot & \cdot & \cdot & \cdot & \cdot & \cdot & \cdot & \cdot & \cdot & \cdot & \cdot & 4 & \cdot & \cdot & \cdot & -4 & -4 \\
\cdot & \cdot & \cdot & \cdot & \cdot & \cdot & \cdot & \cdot & \cdot & \cdot & \cdot & \cdot & \cdot & \cdot & \cdot & \cdot & \cdot & \cdot & \cdot \\
\cdot & \cdot & \cdot & \cdot & \cdot & \cdot & \cdot & \cdot & \cdot & \cdot & \cdot & \cdot & \cdot & \cdot & \cdot & \cdot & \cdot & \cdot & \cdot \\
\cdot & \cdot & \cdot & \cdot & \cdot & \cdot & \cdot & \cdot & \cdot & \cdot & \cdot & 4 & \cdot & 2 & \cdot & 2 & \cdot & -2 & -4 \\
\cdot & \cdot & \cdot & \cdot & \cdot & \cdot & \cdot & \cdot & \cdot & \cdot & \cdot & \cdot & 4 & 2 & 2 & \cdot & \cdot & -4 & -2 \\
\cdot & \cdot & \cdot & \cdot & \cdot & \cdot & \cdot & \cdot & \cdot & \cdot & \cdot & \cdot & \cdot & \cdot & \cdot & \cdot & \cdot & \cdot & \cdot \\
\cdot & \cdot & \cdot & \cdot & \cdot & \cdot & \cdot & \cdot & \cdot & \cdot & 4 & \cdot & \cdot & 4 & 2 & 2 & -2 & -4 & -4 \\
\cdot & \cdot & \cdot & \cdot & \cdot & \cdot & \cdot & \cdot & \cdot & \cdot & \cdot & \cdot & \cdot & \cdot & \cdot & \cdot & \cdot & \cdot & \cdot \\
\cdot & \cdot & \cdot & \cdot & \cdot & \cdot & \cdot & \cdot & \cdot & \cdot & \cdot & \cdot & \cdot & \cdot & \cdot & \cdot & \cdot & \cdot & \cdot \\
\cdot & \cdot & \cdot & \cdot & \cdot & \cdot & \cdot & \cdot & \cdot & \cdot & \cdot & \cdot & \cdot & \cdot & \cdot & \cdot & \cdot & \cdot & \cdot \\\hline
-16 & -8 & -8 & 8 & 8 & \cdot & 16 & 8 & 8 & 4 & \cdot & \cdot & \cdot & \cdot & \cdot & \cdot & \cdot & \cdot & \cdot \\
-8 & -8 & -8 & 8 & 8 & \cdot & \cdot & 8 & 8 & \cdot & \cdot & \cdot & \cdot & \cdot & \cdot & \cdot & \cdot & \cdot & \cdot \\
-8 & -8 & -8 & 8 & 8 & \cdot & \cdot & 8 & 8 & \cdot & \cdot & \cdot & \cdot & \cdot & \cdot & \cdot & \cdot & \cdot & \cdot \\
16 & 16 & 16 & -16 & -16 & \cdot & \cdot & -16 & -16 & \cdot & \cdot & \cdot & \cdot & \cdot & \cdot & \cdot & \cdot & \cdot & \cdot \\
8 & 16 & \cdot & -16 & \cdot & \cdot & \cdot & -16 & \cdot & \cdot & \cdot & \cdot & \cdot & \cdot & \cdot & \cdot & \cdot & \cdot & \cdot \\
8 & \cdot & 16 & \cdot & -16 & \cdot & \cdot & \cdot & -16 & \cdot & \cdot & \cdot & \cdot & \cdot & \cdot & \cdot & \cdot & \cdot & \cdot \\
\cdot & \cdot & \cdot & \cdot & \cdot & \cdot & \cdot & \cdot & \cdot & \cdot & \cdot & \cdot & \cdot & \cdot & \cdot & \cdot & \cdot & \cdot & \cdot \\
8 & \cdot & 16 & \cdot & -16 & \cdot & \cdot & \cdot & -16 & \cdot & \cdot & \cdot & \cdot & \cdot & \cdot & \cdot & \cdot & \cdot & \cdot \\
8 & 16 & \cdot & -16 & \cdot & \cdot & \cdot & -16 & \cdot & \cdot & \cdot & \cdot & \cdot & \cdot & \cdot & \cdot & \cdot & \cdot & \cdot \\
\end{array}\right).\]
\[4A_{y_1}=\left(\begin{array}{@{}*{10}{r}|*{9}{r}@{}}
\cdot & \cdot & \cdot & \cdot & \cdot & \cdot & \cdot & \cdot & \cdot & \cdot & 4 & \cdot & \cdot & \cdot & \cdot & \cdot & \cdot & \cdot & \cdot \\
\cdot & \cdot & \cdot & \cdot & \cdot & \cdot & \cdot & \cdot & \cdot & \cdot & \cdot & \cdot & \cdot & \cdot & -2 & 2 & 2 & \cdot & \cdot \\
\cdot & \cdot & \cdot & \cdot & \cdot & \cdot & \cdot & \cdot & \cdot & \cdot & \cdot & \cdot & \cdot & \cdot & 2 & -2 & 2 & \cdot & \cdot \\
\cdot & \cdot & \cdot & \cdot & \cdot & \cdot & \cdot & \cdot & \cdot & \cdot & \cdot & \cdot & \cdot & \cdot & \cdot & \cdot & \cdot & \cdot & \cdot \\
\cdot & \cdot & \cdot & \cdot & \cdot & \cdot & \cdot & \cdot & \cdot & \cdot & \cdot & \cdot & \cdot & \cdot & \cdot & \cdot & \cdot & \cdot & \cdot \\
\cdot & \cdot & \cdot & \cdot & \cdot & \cdot & \cdot & \cdot & \cdot & \cdot & \cdot & \cdot & \cdot & \cdot & \cdot & \cdot & 4 & \cdot & \cdot \\
\cdot & \cdot & \cdot & \cdot & \cdot & \cdot & \cdot & \cdot & \cdot & \cdot & \cdot & \cdot & \cdot & \cdot & -1 & -1 & 1 & \cdot & \cdot \\
\cdot & \cdot & \cdot & \cdot & \cdot & \cdot & \cdot & \cdot & \cdot & \cdot & \cdot & \cdot & \cdot & \cdot & -1 & 1 & 1 & \cdot & \cdot \\
\cdot & \cdot & \cdot & \cdot & \cdot & \cdot & \cdot & \cdot & \cdot & \cdot & \cdot & \cdot & \cdot & \cdot & 1 & -1 & 1 & \cdot & \cdot \\
\cdot & \cdot & \cdot & \cdot & \cdot & \cdot & \cdot & \cdot & \cdot & \cdot & \cdot & \cdot & \cdot & \cdot & \cdot & \cdot & \cdot & \cdot & \cdot \\\hline
8 & 4 & 4 & -4 & -4 & -4 & -16 & \cdot & \cdot & \cdot & \cdot & \cdot & \cdot & \cdot & \cdot & \cdot & \cdot & \cdot & \cdot \\
4 & 4 & 4 & -4 & -4 & -4 & -8 & \cdot & \cdot & \cdot & \cdot & \cdot & \cdot & \cdot & \cdot & \cdot & \cdot & \cdot & \cdot \\
4 & 4 & 4 & -4 & -4 & -4 & -8 & \cdot & \cdot & \cdot & \cdot & \cdot & \cdot & \cdot & \cdot & \cdot & \cdot & \cdot & \cdot \\
-8 & \cdot & \cdot & 8 & 8 & \cdot & 16 & \cdot & \cdot & \cdot & \cdot & \cdot & \cdot & \cdot & \cdot & \cdot & \cdot & \cdot & \cdot \\
-8 & -8 & -8 & 8 & \cdot & 8 & 16 & \cdot & \cdot & \cdot & \cdot & \cdot & \cdot & \cdot & \cdot & \cdot & \cdot & \cdot & \cdot \\
-8 & -8 & -8 & \cdot & 8 & 8 & 16 & \cdot & \cdot & \cdot & \cdot & \cdot & \cdot & \cdot & \cdot & \cdot & \cdot & \cdot & \cdot \\
\cdot & -8 & -8 & \cdot & \cdot & 8 & \cdot & \cdot & \cdot & \cdot & \cdot & \cdot & \cdot & \cdot & \cdot & \cdot & \cdot & \cdot & \cdot \\
-8 & \cdot & \cdot & \cdot & 8 & \cdot & 16 & \cdot & \cdot & \cdot & \cdot & \cdot & \cdot & \cdot & \cdot & \cdot & \cdot & \cdot & \cdot \\
-8 & \cdot & \cdot & 8 & \cdot & \cdot & 16 & \cdot & \cdot & \cdot & \cdot & \cdot & \cdot & \cdot & \cdot & \cdot & \cdot & \cdot & \cdot \\
\end{array}\right).\]
\clearpage
\subsection*{\texorpdfstring{Residues at $x_2$ and $y_2$}{Residues at x2 and y2}}
\[4A_{x_2}=\left(\begin{array}{@{}*{10}{r}|*{9}{r}@{}}
\cdot & \cdot & \cdot & \cdot & \cdot & \cdot & \cdot & \cdot & \cdot & \cdot & \cdot & \cdot & \cdot & \cdot & \cdot & \cdot & \cdot & \cdot & \cdot \\
\cdot & \cdot & \cdot & \cdot & \cdot & \cdot & \cdot & \cdot & \cdot & \cdot & \cdot & \cdot & \cdot & \cdot & 4 & \cdot & -4 & \cdot & -4 \\
\cdot & \cdot & \cdot & \cdot & \cdot & \cdot & \cdot & \cdot & \cdot & \cdot & \cdot & \cdot & \cdot & \cdot & \cdot & \cdot & \cdot & \cdot & \cdot \\
\cdot & \cdot & \cdot & \cdot & \cdot & \cdot & \cdot & \cdot & \cdot & \cdot & 4 & \cdot & \cdot & \cdot & 2 & 2 & -2 & \cdot & -4 \\
\cdot & \cdot & \cdot & \cdot & \cdot & \cdot & \cdot & \cdot & \cdot & \cdot & \cdot & \cdot & \cdot & \cdot & \cdot & \cdot & \cdot & \cdot & \cdot \\
\cdot & \cdot & \cdot & \cdot & \cdot & \cdot & \cdot & \cdot & \cdot & \cdot & \cdot & \cdot & 4 & 2 & 2 & \cdot & -4 & \cdot & -2 \\
\cdot & \cdot & \cdot & \cdot & \cdot & \cdot & \cdot & \cdot & \cdot & \cdot & \cdot & \cdot & \cdot & \cdot & \cdot & \cdot & \cdot & \cdot & \cdot \\
\cdot & \cdot & \cdot & \cdot & \cdot & \cdot & \cdot & \cdot & \cdot & \cdot & \cdot & 4 & \cdot & 2 & 4 & 2 & -4 & -2 & -4 \\
\cdot & \cdot & \cdot & \cdot & \cdot & \cdot & \cdot & \cdot & \cdot & \cdot & \cdot & \cdot & \cdot & \cdot & \cdot & \cdot & \cdot & \cdot & \cdot \\
\cdot & \cdot & \cdot & \cdot & \cdot & \cdot & \cdot & \cdot & \cdot & \cdot & \cdot & \cdot & \cdot & \cdot & \cdot & \cdot & \cdot & \cdot & \cdot \\\hline
-8 & -8 & -8 & 8 & \cdot & 8 & 8 & \cdot & 8 & \cdot & \cdot & \cdot & \cdot & \cdot & \cdot & \cdot & \cdot & \cdot & \cdot \\
-8 & -16 & -8 & 8 & \cdot & 8 & 8 & 16 & 8 & 4 & \cdot & \cdot & \cdot & \cdot & \cdot & \cdot & \cdot & \cdot & \cdot \\
-8 & -8 & -8 & 8 & \cdot & 8 & 8 & \cdot & 8 & \cdot & \cdot & \cdot & \cdot & \cdot & \cdot & \cdot & \cdot & \cdot & \cdot \\
16 & 8 & \cdot & -16 & \cdot & \cdot & -16 & \cdot & \cdot & \cdot & \cdot & \cdot & \cdot & \cdot & \cdot & \cdot & \cdot & \cdot & \cdot \\
16 & 16 & 16 & -16 & \cdot & -16 & -16 & \cdot & -16 & \cdot & \cdot & \cdot & \cdot & \cdot & \cdot & \cdot & \cdot & \cdot & \cdot \\
\cdot & 8 & 16 & \cdot & \cdot & -16 & \cdot & \cdot & -16 & \cdot & \cdot & \cdot & \cdot & \cdot & \cdot & \cdot & \cdot & \cdot & \cdot \\
\cdot & 8 & 16 & \cdot & \cdot & -16 & \cdot & \cdot & -16 & \cdot & \cdot & \cdot & \cdot & \cdot & \cdot & \cdot & \cdot & \cdot & \cdot \\
\cdot & \cdot & \cdot & \cdot & \cdot & \cdot & \cdot & \cdot & \cdot & \cdot & \cdot & \cdot & \cdot & \cdot & \cdot & \cdot & \cdot & \cdot & \cdot \\
16 & 8 & \cdot & -16 & \cdot & \cdot & -16 & \cdot & \cdot & \cdot & \cdot & \cdot & \cdot & \cdot & \cdot & \cdot & \cdot & \cdot & \cdot \\
\end{array}\right).\]
\[4A_{y_2}=\left(\begin{array}{@{}*{10}{r}|*{9}{r}@{}}
\cdot & \cdot & \cdot & \cdot & \cdot & \cdot & \cdot & \cdot & \cdot & \cdot & \cdot & \cdot & \cdot & -2 & \cdot & 2 & \cdot & 2 & \cdot \\
\cdot & \cdot & \cdot & \cdot & \cdot & \cdot & \cdot & \cdot & \cdot & \cdot & \cdot & 4 & \cdot & \cdot & \cdot & \cdot & \cdot & \cdot & \cdot \\
\cdot & \cdot & \cdot & \cdot & \cdot & \cdot & \cdot & \cdot & \cdot & \cdot & \cdot & \cdot & \cdot & 2 & \cdot & -2 & \cdot & 2 & \cdot \\
\cdot & \cdot & \cdot & \cdot & \cdot & \cdot & \cdot & \cdot & \cdot & \cdot & \cdot & \cdot & \cdot & \cdot & \cdot & \cdot & \cdot & \cdot & \cdot \\
\cdot & \cdot & \cdot & \cdot & \cdot & \cdot & \cdot & \cdot & \cdot & \cdot & \cdot & \cdot & \cdot & \cdot & \cdot & \cdot & \cdot & 4 & \cdot \\
\cdot & \cdot & \cdot & \cdot & \cdot & \cdot & \cdot & \cdot & \cdot & \cdot & \cdot & \cdot & \cdot & \cdot & \cdot & \cdot & \cdot & \cdot & \cdot \\
\cdot & \cdot & \cdot & \cdot & \cdot & \cdot & \cdot & \cdot & \cdot & \cdot & \cdot & \cdot & \cdot & -1 & \cdot & 1 & \cdot & 1 & \cdot \\
\cdot & \cdot & \cdot & \cdot & \cdot & \cdot & \cdot & \cdot & \cdot & \cdot & \cdot & \cdot & \cdot & -1 & \cdot & -1 & \cdot & 1 & \cdot \\
\cdot & \cdot & \cdot & \cdot & \cdot & \cdot & \cdot & \cdot & \cdot & \cdot & \cdot & \cdot & \cdot & 1 & \cdot & -1 & \cdot & 1 & \cdot \\
\cdot & \cdot & \cdot & \cdot & \cdot & \cdot & \cdot & \cdot & \cdot & \cdot & \cdot & \cdot & \cdot & \cdot & \cdot & \cdot & \cdot & \cdot & \cdot \\\hline
4 & 4 & 4 & -4 & -4 & -4 & \cdot & -8 & \cdot & \cdot & \cdot & \cdot & \cdot & \cdot & \cdot & \cdot & \cdot & \cdot & \cdot \\
4 & 8 & 4 & -4 & -4 & -4 & \cdot & -16 & \cdot & \cdot & \cdot & \cdot & \cdot & \cdot & \cdot & \cdot & \cdot & \cdot & \cdot \\
4 & 4 & 4 & -4 & -4 & -4 & \cdot & -8 & \cdot & \cdot & \cdot & \cdot & \cdot & \cdot & \cdot & \cdot & \cdot & \cdot & \cdot \\
-8 & -8 & -8 & 8 & 8 & \cdot & \cdot & 16 & \cdot & \cdot & \cdot & \cdot & \cdot & \cdot & \cdot & \cdot & \cdot & \cdot & \cdot \\
\cdot & -8 & \cdot & 8 & \cdot & 8 & \cdot & 16 & \cdot & \cdot & \cdot & \cdot & \cdot & \cdot & \cdot & \cdot & \cdot & \cdot & \cdot \\
-8 & -8 & -8 & \cdot & 8 & 8 & \cdot & 16 & \cdot & \cdot & \cdot & \cdot & \cdot & \cdot & \cdot & \cdot & \cdot & \cdot & \cdot \\
\cdot & -8 & \cdot & \cdot & \cdot & 8 & \cdot & 16 & \cdot & \cdot & \cdot & \cdot & \cdot & \cdot & \cdot & \cdot & \cdot & \cdot & \cdot \\
-8 & \cdot & -8 & \cdot & 8 & \cdot & \cdot & \cdot & \cdot & \cdot & \cdot & \cdot & \cdot & \cdot & \cdot & \cdot & \cdot & \cdot & \cdot \\
\cdot & -8 & \cdot & 8 & \cdot & \cdot & \cdot & 16 & \cdot & \cdot & \cdot & \cdot & \cdot & \cdot & \cdot & \cdot & \cdot & \cdot & \cdot \\
\end{array}\right).\]
\clearpage
\subsection*{\texorpdfstring{Residues at $x_3$ and $y_3$}{Residues at x3 and y3}}
\[4A_{x_3}=\left(\begin{array}{@{}*{10}{r}|*{9}{r}@{}}
\cdot & \cdot & \cdot & \cdot & \cdot & \cdot & \cdot & \cdot & \cdot & \cdot & \cdot & \cdot & \cdot & \cdot & \cdot & \cdot & \cdot & \cdot & \cdot \\
\cdot & \cdot & \cdot & \cdot & \cdot & \cdot & \cdot & \cdot & \cdot & \cdot & \cdot & \cdot & \cdot & \cdot & \cdot & \cdot & \cdot & \cdot & \cdot \\
\cdot & \cdot & \cdot & \cdot & \cdot & \cdot & \cdot & \cdot & \cdot & \cdot & \cdot & \cdot & \cdot & \cdot & \cdot & 4 & -4 & -4 & \cdot \\
\cdot & \cdot & \cdot & \cdot & \cdot & \cdot & \cdot & \cdot & \cdot & \cdot & \cdot & \cdot & \cdot & \cdot & \cdot & \cdot & \cdot & \cdot & \cdot \\
\cdot & \cdot & \cdot & \cdot & \cdot & \cdot & \cdot & \cdot & \cdot & \cdot & 4 & \cdot & \cdot & \cdot & 2 & 2 & -2 & -4 & \cdot \\
\cdot & \cdot & \cdot & \cdot & \cdot & \cdot & \cdot & \cdot & \cdot & \cdot & \cdot & 4 & \cdot & 2 & \cdot & 2 & -4 & -2 & \cdot \\
\cdot & \cdot & \cdot & \cdot & \cdot & \cdot & \cdot & \cdot & \cdot & \cdot & \cdot & \cdot & \cdot & \cdot & \cdot & \cdot & \cdot & \cdot & \cdot \\
\cdot & \cdot & \cdot & \cdot & \cdot & \cdot & \cdot & \cdot & \cdot & \cdot & \cdot & \cdot & \cdot & \cdot & \cdot & \cdot & \cdot & \cdot & \cdot \\
\cdot & \cdot & \cdot & \cdot & \cdot & \cdot & \cdot & \cdot & \cdot & \cdot & \cdot & \cdot & 4 & 2 & 2 & 4 & -4 & -4 & -2 \\
\cdot & \cdot & \cdot & \cdot & \cdot & \cdot & \cdot & \cdot & \cdot & \cdot & \cdot & \cdot & \cdot & \cdot & \cdot & \cdot & \cdot & \cdot & \cdot \\\hline
-8 & -8 & -8 & \cdot & 8 & 8 & 8 & 8 & \cdot & \cdot & \cdot & \cdot & \cdot & \cdot & \cdot & \cdot & \cdot & \cdot & \cdot \\
-8 & -8 & -8 & \cdot & 8 & 8 & 8 & 8 & \cdot & \cdot & \cdot & \cdot & \cdot & \cdot & \cdot & \cdot & \cdot & \cdot & \cdot \\
-8 & -8 & -16 & \cdot & 8 & 8 & 8 & 8 & 16 & 4 & \cdot & \cdot & \cdot & \cdot & \cdot & \cdot & \cdot & \cdot & \cdot \\
16 & \cdot & 8 & \cdot & -16 & \cdot & -16 & \cdot & \cdot & \cdot & \cdot & \cdot & \cdot & \cdot & \cdot & \cdot & \cdot & \cdot & \cdot \\
\cdot & 16 & 8 & \cdot & \cdot & -16 & \cdot & -16 & \cdot & \cdot & \cdot & \cdot & \cdot & \cdot & \cdot & \cdot & \cdot & \cdot & \cdot \\
16 & 16 & 16 & \cdot & -16 & -16 & -16 & -16 & \cdot & \cdot & \cdot & \cdot & \cdot & \cdot & \cdot & \cdot & \cdot & \cdot & \cdot \\
\cdot & 16 & 8 & \cdot & \cdot & -16 & \cdot & -16 & \cdot & \cdot & \cdot & \cdot & \cdot & \cdot & \cdot & \cdot & \cdot & \cdot & \cdot \\
16 & \cdot & 8 & \cdot & -16 & \cdot & -16 & \cdot & \cdot & \cdot & \cdot & \cdot & \cdot & \cdot & \cdot & \cdot & \cdot & \cdot & \cdot \\
\cdot & \cdot & \cdot & \cdot & \cdot & \cdot & \cdot & \cdot & \cdot & \cdot & \cdot & \cdot & \cdot & \cdot & \cdot & \cdot & \cdot & \cdot & \cdot \\
\end{array}\right).\]
\[4A_{y_3}=\left(\begin{array}{@{}*{10}{r}|*{9}{r}@{}}
\cdot & \cdot & \cdot & \cdot & \cdot & \cdot & \cdot & \cdot & \cdot & \cdot & \cdot & \cdot & \cdot & -2 & 2 & \cdot & \cdot & \cdot & 2 \\
\cdot & \cdot & \cdot & \cdot & \cdot & \cdot & \cdot & \cdot & \cdot & \cdot & \cdot & \cdot & \cdot & 2 & -2 & \cdot & \cdot & \cdot & 2 \\
\cdot & \cdot & \cdot & \cdot & \cdot & \cdot & \cdot & \cdot & \cdot & \cdot & \cdot & \cdot & 4 & \cdot & \cdot & \cdot & \cdot & \cdot & \cdot \\
\cdot & \cdot & \cdot & \cdot & \cdot & \cdot & \cdot & \cdot & \cdot & \cdot & \cdot & \cdot & \cdot & \cdot & \cdot & \cdot & \cdot & \cdot & 4 \\
\cdot & \cdot & \cdot & \cdot & \cdot & \cdot & \cdot & \cdot & \cdot & \cdot & \cdot & \cdot & \cdot & \cdot & \cdot & \cdot & \cdot & \cdot & \cdot \\
\cdot & \cdot & \cdot & \cdot & \cdot & \cdot & \cdot & \cdot & \cdot & \cdot & \cdot & \cdot & \cdot & \cdot & \cdot & \cdot & \cdot & \cdot & \cdot \\
\cdot & \cdot & \cdot & \cdot & \cdot & \cdot & \cdot & \cdot & \cdot & \cdot & \cdot & \cdot & \cdot & -1 & 1 & \cdot & \cdot & \cdot & 1 \\
\cdot & \cdot & \cdot & \cdot & \cdot & \cdot & \cdot & \cdot & \cdot & \cdot & \cdot & \cdot & \cdot & 1 & -1 & \cdot & \cdot & \cdot & 1 \\
\cdot & \cdot & \cdot & \cdot & \cdot & \cdot & \cdot & \cdot & \cdot & \cdot & \cdot & \cdot & \cdot & -1 & -1 & \cdot & \cdot & \cdot & 1 \\
\cdot & \cdot & \cdot & \cdot & \cdot & \cdot & \cdot & \cdot & \cdot & \cdot & \cdot & \cdot & \cdot & \cdot & \cdot & \cdot & \cdot & \cdot & \cdot \\\hline
4 & 4 & 4 & -4 & -4 & -4 & \cdot & \cdot & -8 & \cdot & \cdot & \cdot & \cdot & \cdot & \cdot & \cdot & \cdot & \cdot & \cdot \\
4 & 4 & 4 & -4 & -4 & -4 & \cdot & \cdot & -8 & \cdot & \cdot & \cdot & \cdot & \cdot & \cdot & \cdot & \cdot & \cdot & \cdot \\
4 & 4 & 8 & -4 & -4 & -4 & \cdot & \cdot & -16 & \cdot & \cdot & \cdot & \cdot & \cdot & \cdot & \cdot & \cdot & \cdot & \cdot \\
-8 & -8 & -8 & 8 & 8 & \cdot & \cdot & \cdot & 16 & \cdot & \cdot & \cdot & \cdot & \cdot & \cdot & \cdot & \cdot & \cdot & \cdot \\
-8 & -8 & -8 & 8 & \cdot & 8 & \cdot & \cdot & 16 & \cdot & \cdot & \cdot & \cdot & \cdot & \cdot & \cdot & \cdot & \cdot & \cdot \\
\cdot & \cdot & -8 & \cdot & 8 & 8 & \cdot & \cdot & 16 & \cdot & \cdot & \cdot & \cdot & \cdot & \cdot & \cdot & \cdot & \cdot & \cdot \\
\cdot & \cdot & -8 & \cdot & \cdot & 8 & \cdot & \cdot & 16 & \cdot & \cdot & \cdot & \cdot & \cdot & \cdot & \cdot & \cdot & \cdot & \cdot \\
\cdot & \cdot & -8 & \cdot & 8 & \cdot & \cdot & \cdot & 16 & \cdot & \cdot & \cdot & \cdot & \cdot & \cdot & \cdot & \cdot & \cdot & \cdot \\
-8 & -8 & \cdot & 8 & \cdot & \cdot & \cdot & \cdot & \cdot & \cdot & \cdot & \cdot & \cdot & \cdot & \cdot & \cdot & \cdot & \cdot & \cdot \\
\end{array}\right).\]

\endgroup

\endgroup
\fi
\end{document}